\documentclass[11pt]{article}
\usepackage[margin=1in]{geometry}
\usepackage{amsmath,amssymb,amsthm}
\usepackage{graphicx}
\usepackage{enumitem}
\usepackage{color}
\usepackage{cite}
\usepackage{hyperref}
\usepackage{authblk}
\usepackage[section]{placeins}

\newtheorem{theorem}{Theorem}
\newtheorem{proposition}{Proposition}
\newtheorem{corollary}{Corollary}
\newtheorem{lemma}{Lemma}

\newtheorem{result}{Result}
\newenvironment{summary}%
  {\par\medskip\noindent\textit{Summary.}\ \ignorespaces}%
  {\par\smallskip\centerline{\rule{0.3\linewidth}{0.4pt}}\par\medskip}
\newenvironment{inwords}%
  {\par\smallskip\noindent\textit{Physical content.}\ \ignorespaces}%
  {\par\smallskip}

\begin{document}

\title{Singularities, edges and tails of the stationary density of systems
driven by heavy-tailed intermittent forcing}

\author[1]{M.~Bianucci\thanks{Corresponding author. E-mail: marco.bianucci@cnr.it}}
\affil[1]{Istituto di Scienze Marine, Consiglio Nazionale delle Ricerche (ISMAR--CNR), 19032 Lerici (SP), Italy}
\author[2]{R.~Mannella}
\affil[2]{Dipartimento di Fisica, Universit\`a di Pisa, Largo B.~Pontecorvo 3, 56127 Pisa, Italy}
\date{}
\maketitle

\begin{abstract}
A system driven by intermittent forcing, which holds a random value for a
random time, follows during each epoch the deterministic flow at the current
value of the forcing, the frozen flow. When the durations of the epochs are
heavy-tailed, single long epochs shape the stationary density, beyond the
reach of any finite set of cumulants of the forcing. We show that the distance
from the fixed point of a frozen flow acts as a logarithmic clock: coming
within a distance $r$ of it requires the forcing to have held the
corresponding value for a time $\lambda^{-1}\ln(1/r)$, where $\lambda$ is the
relaxation rate there. For subexponential waiting times the stationary
density therefore diverges at the fixed point of every atom of the jump law,
whatever the parameters, with a universal profile: $|x-x^*|^{-1}$ times the
waiting-time survival function evaluated at $\lambda^{-1}\ln(1/|x-x^*|)$.
Sampling at the renewal instants underestimates these peaks. For continuous
jump laws the density vanishes at an edge $x_e$ of its support only as a
power of $1/\ln(1/|x-x_e|)$ for power-law waiting times. When some frozen
flows are unstable but the dynamics is stable on average, the stationary
tails decay more slowly than any power, without a Kesten exponent, and all
the moments diverge, even for waiting times with finite moments of all
orders. Discrete approximations with $N$ atoms, exact for the correlations of
the forcing up to order $2N-1$, converge no faster than $1/N$, up to slowly
varying factors. The tails are proved for a linear model with correlated
additive and multiplicative forcing, the other results for general
one-dimensional systems; all are confirmed numerically, with exact methods,
on that model.
\end{abstract}


\section{Introduction\label{sec:intro}}

Intermittent forcing, which stays nearly constant over random
time intervals and switches abruptly between them, drives systems as different as
L\'evy walkers~\cite{swkPRL58,zdkRMP87}, blinking nanoscale
emitters~\cite{kfhgJCP112,shbPT62}, intermittent
flows~\cite{pmCMP74,mJP41} and the El Ni\~no--Southern Oscillation, through
episodic westerly wind bursts~\cite{eytJC18,jltzGRL34}. A minimal model is a
renewal step process $\xi[t]$: at each renewal an amplitude $\xi$ is drawn
from a jump law $p(\xi)$ and held for a waiting time $\theta$ drawn from a
density $\psi(\theta)$, and a variable $x$ driven by it obeys
\begin{equation}
\dot x=f_{\xi[t]}(x):=-C(x)+\epsilon\,I(x)\,\xi[t] .
\label{eq:SDE}
\end{equation}

Two exact descriptions are available~\cite{bmCSF216}. The cumulant route
writes a master equation for the probability density, whose memory kernel
has the totally time-ordered ($G$-) cumulants of the forcing as coefficients. In two
previous works~\cite{bmP1,bmP2} (Papers~I and~II) we showed that, for
heavy-tailed waiting times, these coefficients cross over at long lags from
the Boolean cumulants to the ordinary moments of the jump law, so that the
long-lag kernel becomes an average over the frozen flows, the deterministic
flows at fixed $\xi$, weighted by $\xi^2p(\xi)$; we also identified the
waiting-time laws for which this happens and the consequences for the
closures of the kernel.
The kernel gives the averages of smooth observables, such as the stationary
mean. It does not give, through any finite truncation, the stationary density
itself: its support, its singularities and its tails depend on global
properties of the jump law, such as its atoms and the extreme values of its
support, that no finite set of cumulants determines. Heavy tails make this
limitation sharper: as shown below, in an unstable regime no positive moment
of the stationary state is finite, so that no set of moments characterizes it.

The frozen-noise route~\cite{bmCSF216} describes the stationary density
directly. Between two renewals the trajectory follows a frozen flow, so that,
sampled at the renewal instants, the dynamics reduces to a random map, and in
continuous time the state is the image of the state at the last renewal
through the frozen flow of the current epoch. For exponential waiting times
this route gives the support of the density, power-law singularities at the
frozen fixed points whose exponents depend on the parameters, and power-law
tails with a Kesten exponent in an unstable regime~\cite{bmCSF216}.

Here we follow the frozen-noise route for general waiting times. The central
observation is that, near an attracting fixed point $x^*$ of a frozen flow,
the distance from $x^*$ is a logarithmic clock: to come within a distance $r$
of $x^*$ from a distance of order one, the forcing must have held the
corresponding value for at least the time $\lambda^{-1}\ln(1/r)$, where
$\lambda$ is the relaxation rate at $x^*$. The
statistics of the stationary state near $x^*$ is therefore the image of the
statistics of the age of the current run of epochs with that value. For
subexponential waiting times, whose single long epochs dominate, this gives
\begin{equation}
\Pr\big[|x-x^*_i|<r,\ \xi=\xi_i\big]\simeq w_i\,P_1\Big(\frac{\ln(1/r)}{\lambda_i}\Big),
\label{eq:clock_intro}
\end{equation}
where $w_i$ is the weight of the atom $\xi_i$ of the jump law, $\lambda_i$ the
relaxation rate at its frozen fixed point $x_i^*$, and $P_1$ the
probability that one epoch covers a given time interval. The main results
are the following.
\begin{enumerate}[label=(\roman*)]
\item For subexponential waiting times the stationary density diverges at
\emph{every} frozen fixed point of an atom of the jump law, interior or at the
edge of the support, whatever the parameters, with the universal profile
$w_i\Psi\big(\lambda_i^{-1}\ln(1/r)\big)/(\tau\lambda_ir)$ at a distance $r$,
summed over the two sides, where $\Psi$ is the
waiting-time survival function and $\tau$ the mean waiting time
(Theorem~\ref{thm:edge}). For Poissonian renewal a divergence occurs
only for some parameter values.
\item Sampled at the renewal instants, the same peaks are weaker, by a
factor of order $\Psi/P_1$, which tends to zero: the renewal instants
under-sample the long epochs that build them (Corollary~\ref{cor:renewal}).
\item For subexponential waiting times and continuous jump laws, the
stationary probability within a distance $r$ of an edge of the support is $r$ times $P_1$ evaluated at a logarithm:
on average, the density vanishes at the edges only as a power of
$1/\ln(1/r)$ for power-law waiting times (Theorem~\ref{thm:edge2}).
\item For power-law and stretched-exponential waiting times, when some frozen
flows are unstable but the dynamics is stable on average, the stationary
tails are produced by a single long unstable epoch and decay as $P_1$
evaluated at a logarithm of the level: more slowly than any power, without a
Kesten exponent, so that all the moments diverge even when the waiting times
have finite moments of all orders. This holds also when the frozen rate
vanishes inside the support of a continuous jump law
(Theorem~\ref{thm:tails}).
\item For subexponential waiting times, discrete approximations of a
continuous jump law by Gauss
quadratures with $N$ atoms, which reproduce exactly the correlation functions
of the forcing up to order $2N-1$, converge to the true stationary law, in
Kolmogorov distance, no faster than $1/N$, up to slowly varying factors
(Proposition~\ref{prop:atoms}).
\end{enumerate}
All these statements are exact asymptotic results. Items (i)--(iii) and (v)
are proved for general one-dimensional systems~\eqref{eq:SDE} in a stable
regime; item (iv) is proved for the linear model with correlated additive and
multiplicative forcing (LIMI/CAM) and derived for drifts that are linear at
large $|x|$ (Result~\ref{res:tails}). All of them are tested numerically on
the LIMI/CAM model with exact methods.

The paper is organized as follows. Section~\ref{sec:setting} sets up the
frozen-noise route and its exact age--flow representation.
Section~\ref{sec:clock} derives the logarithmic clock and its consequences
for the singularities and the edges, Section~\ref{sec:unstable} the tails in
the unstable regime, and Section~\ref{sec:atoms} the convergence of discrete
approximations. Section~\ref{sec:limi} tests the results on the LIMI/CAM model.
Section~\ref{sec:discussion} discusses them, and
Section~\ref{sec:conclusions} summarizes them. Proofs are collected in
Appendix~\ref{app:proofs} and numerical methods in Appendix~\ref{app:numerics}.
As in Papers~I and~II, statements that are proved are called theorems,
propositions, lemmas and corollaries, and statements that are derived but not
proved in full are called results.

\section{Setting: frozen flows and the age--flow representation\label{sec:setting}}

\begin{summary}
Between two renewals the system follows the deterministic flow at the current
value of the forcing. The stationary state is the image, through this frozen
flow, of the state at the last renewal, after a time equal to the age of the
current epoch. The support of the stationary density is fixed by the frozen
fixed points and does not depend on the waiting times; how probability
accumulates near them does.
\end{summary}

\paragraph{Forcing.} Successive epochs carry independent and identically
distributed amplitude--duration pairs $(\xi_k,\theta_k)$, with amplitude and
duration independent within each pair. The jump law $p(\xi)$ may contain
atoms, $w_i\,\delta(\xi-\xi_i)$; the waiting-time density $\psi(\theta)$ is
bounded, with survival function $\Psi(\theta)=\int_\theta^\infty\psi$ and mean
$\tau<\infty$. In the stationary regime the probability that no renewal
occurs in an interval of length $\vartheta$, i.e.\ that one epoch covers it,
is
\begin{equation}
P_1(\vartheta)=\frac1\tau\int_\vartheta^\infty\Psi(s)\,\mathrm ds ,
\label{eq:P1}
\end{equation}
and the age of the epoch in progress at a given time has density
$f_e=\Psi/\tau=-P_1'$. The reference laws are the Pareto, or Manneville,
density, with $\Psi(\theta)=[T/(\theta+T)]^{\mu-1}$, $\tau=T/(\mu-2)$ and
$P_1(\vartheta)=[T/(\vartheta+T)]^{\mu-2}$ for $\mu>2$, the
stretched-exponential density with
$\Psi(\theta)=\exp[1-(1+\theta/T)^\nu]$, $0<\nu<1$, and the exponential
density, $\Psi=e^{-\theta/\tau}$, for which renewal is Poissonian. A law is
called \emph{subexponential} if the tail of the sum of two independent
waiting times is asymptotically twice the tail of one, i.e.\ if a large sum is
most likely produced by a single large term; power laws with $\mu>1$ and
stretched exponentials are subexponential, exponential laws are
not~\cite{foss2013,embrechts1997}. Subexponential laws are long-tailed,
$\Psi(\vartheta+s)/\Psi(\vartheta)\to1$ for every fixed $s$, and decay more
slowly than any exponential; so does $P_1$, as follows from
Eq.~\eqref{eq:P1}.

\paragraph{Frozen flows.} For each value $\xi$ of the forcing,
Eq.~\eqref{eq:SDE} defines the frozen flow $\dot x=f_\xi(x)$, with flow map
$\phi^t_\xi$. We work in the \emph{stable regime}: for every $\xi$ in the
support of $p$, which we take compact, $f_\xi$ is twice continuously
differentiable and has a single fixed point $x^*(\xi)$, which attracts every
point of the region visited by the system and is hyperbolic, with rate
$\lambda(\xi):=-f_\xi'\big(x^*(\xi)\big)>0$; $x^*$ and $\lambda$ depend
continuously on $\xi$, and the coupling $I(x)$ does not vanish on the region
visited by the system. In one dimension the rate $\lambda(\xi)$ is not only a
local quantity. The coordinate
\begin{equation}
h_\xi(x):=\big(x-x^*(\xi)\big)\exp\int_{x^*(\xi)}^x\Big[-\frac{\lambda(\xi)}{f_\xi(y)}
-\frac1{y-x^*(\xi)}\Big]\mathrm dy ,
\label{eq:linearizing}
\end{equation}
whose integrand is regular at $x^*(\xi)$, is increasing on the basin, with
$h_\xi'(x^*)=1$, and obeys $\dot h_\xi=-\lambda(\xi)h_\xi$ along the frozen
flow, so that $\phi^t_\xi(x)=h_\xi^{-1}\big(e^{-\lambda(\xi)t}h_\xi(x)\big)$:
every frozen flow is exactly linear, with rate $\lambda(\xi)$, in its own
coordinate. For a discrete jump law we write $x_i^*:=x^*(\xi_i)$ and
$\lambda_i:=\lambda(\xi_i)$.

\paragraph{The LIMI/CAM model.} The linear model with correlated additive and
multiplicative forcing,
\begin{equation}
\dot x=-\gamma x+\epsilon\,\xi[t]\,(1+\beta x),
\label{eq:limi}
\end{equation}
is widely used for skewed and heavy-tailed atmospheric and oceanic
statistics~\cite{ssJC22,psCHAOS22,sAR101,spCHAOS25} and for ENSO driven by
state-dependent forcing~\cite{bGRL43,bcmmCHAOS28,bmCHAOS31,ljJAS67,bmCHAOS34}.
Its frozen flows are linear, $h_\xi(x)=x-x^*(\xi)$, with
\begin{equation}
x^*(\xi)=\frac{\epsilon\xi}{\lambda(\xi)},\qquad
\lambda(\xi)=\gamma-\epsilon\beta\xi .
\label{eq:limi_frozen}
\end{equation}
The system is in the stable regime if $\lambda>0$ on the support of $p$,
i.e., for $\epsilon\beta>0$, if the support lies below
$\xi_{\rm c}=\gamma/(\epsilon\beta)$; frozen flows with $\xi>\xi_{\rm c}$ are
unstable. The variable $u:=1+\beta x$ obeys
$\dot u=-\lambda(\xi[t])\,u+\gamma$; since $\dot u=\gamma>0$ at $u=0$, the
half-line $u>0$, i.e.\ $x>-1/\beta$, is invariant.

\paragraph{Random map and support.} Sampled at the renewal instants, the
dynamics reduces to the random map $x_{k+1}=\phi^{\theta_k}_{\xi_k}(x_k)$, where
$x_k$ is the state at the $k$-th renewal and the pairs $(\xi_k,\theta_k)$ are
independent and identically distributed; for the LIMI/CAM model it is
the random affine recursion $x_{k+1}=A_kx_k+(1-A_k)\,x^*(\xi_k)$, with the
multiplier $A_k=e^{-\lambda(\xi_k)\theta_k}$. We assume that
the random map has a unique stationary law $\pi_{\rm R}$, the law of the state
at the renewal instants. This holds, for instance, when the maps contract on
average, $\mathbb E\big[\ln\operatorname{Lip}\phi^\theta_\xi\big]<0$, together
with a mild moment condition~\cite{dfSIAM41}; for the LIMI/CAM model the
condition reads $\tau\langle\lambda\rangle_\xi>0$, with
$\langle\lambda\rangle_\xi:=\int\lambda(\xi)p(\xi)\,\mathrm d\xi$. It holds
throughout the stable regime, and, since for random affine recursions a
logarithmic moment condition suffices~\cite{bdm2016}, also when some frozen
flows are unstable but $\langle\lambda\rangle_\xi>0$
(Section~\ref{sec:unstable}). In one dimension a frozen flow moves every point
monotonically towards its fixed point without crossing it, and therefore maps
the interval spanned by the fixed points into itself. In the stable regime the
support of the stationary density is therefore contained in
\begin{equation}
S=\big[x_-,x_+\big],\qquad x_-:=\min_\xi x^*(\xi),\quad x_+:=\max_\xi x^*(\xi),
\label{eq:support}
\end{equation}
the extrema being taken over the support of $p$. If $\psi$ is positive on
$(0,\infty)$, as for all the waiting-time laws considered here, the support is
the whole of $S$: an epoch whose fixed point is close to $x_-$ brings the state
below any interior point $y$ of $S$, and a following epoch whose fixed point is
close to $x_+$ crosses $y$, and ends close to it if its duration falls in a
suitable interval; all these events have positive probability. As for
Poissonian renewal~\cite{bmCSF216}, $S$ does not depend on $\psi$.

\paragraph{Age--flow representation.} For non-exponential waiting times the
distribution of $x$ at the renewal instants differs in general from the
continuous-time stationary distribution, since the property that Poisson
arrivals see time averages is lost. The two are related exactly.

\begin{proposition}[Age--flow representation]
\label{prop:palm}
In the stationary regime, the state at a given time has the law of
\begin{equation}
x_{\rm st}=\phi^a_\xi(x_{\rm R}),\qquad
x_{\rm R}\sim\pi_{\rm R},\quad \xi\sim p,\quad a\sim f_e=\Psi/\tau ,
\label{eq:palm}
\end{equation}
with $x_{\rm R}$, $\xi$ and $a$ independent.
\end{proposition}

\noindent The epoch in progress at a stationary observation time has an age
with density $f_e$ and an amplitude distributed according to $p$,
independently of the age and of the past; the state at its start has the law
$\pi_{\rm R}$, since it is determined by the previous epochs. The proof, in
Appendix~\ref{app:palm}, is the cycle formula of stationary renewal processes.
Equation~\eqref{eq:palm} also gives a sampler of the continuous-time
stationary density that requires no simulation in continuous time, $x_{\rm R}$
being obtained by iterating the random map; we use it in
Section~\ref{sec:limi}.

\section{The logarithmic clock: singularities and edges\label{sec:clock}}

\begin{summary}
Near an attracting frozen fixed point the distance from it is a logarithmic
clock, which reads the age of the current run of epochs with the
corresponding value of the forcing. For subexponential waiting times this age
has the single-epoch statistics $w_iP_1$, and the stationary density diverges
at every frozen fixed point of an atom, with a universal profile. Sampled at
the renewal instants the peaks are weaker. For continuous jump laws the
same mechanism makes the density vanish at the edges of its support only
logarithmically.
\end{summary}

\paragraph{Runs and their ages.} Let $\xi_i$ be an atom of the jump law, with
weight $0<w_i<1$. A \emph{run} of value $\xi_i$ is a maximal sequence of
consecutive epochs with that value. Let
\[
G_i(\vartheta):=\Pr\big[\xi[t']=\xi_i\ \text{for all}\ t'\in[t-\vartheta,t]\big]
\]
be the stationary probability that the current run of value $\xi_i$ has lasted
longer than $\vartheta$, with $G_i(\vartheta)=w_i$ for $\vartheta\le0$, and
$g_i:=-G_i'$ the density of its age. They are properties of the forcing alone.

\begin{lemma}[Ages of runs]
\label{lem:runs}
Let $L:=\theta_0+\dots+\theta_K$, where the $\theta_k$ are independent
waiting times and $K$ is independent of them, with
$\Pr[K\ge k]=w_i^k$. Then, for $\vartheta\ge0$,
\begin{equation}
G_i(\vartheta)=\frac{w_i(1-w_i)}{\tau}\int_\vartheta^\infty\Pr[L>s]\,\mathrm ds,
\qquad
g_i(\vartheta)=\frac{w_i(1-w_i)}{\tau}\Pr[L>\vartheta] .
\label{eq:runs}
\end{equation}
\begin{enumerate}[label=(\roman*)]
\item For Poissonian renewal,
$G_i(\vartheta)=w_i\,e^{-(1-w_i)\vartheta/\tau}$.
\item For subexponential waiting times,
$\Pr[L>\vartheta]\sim\Psi(\vartheta)/(1-w_i)$, so that
\begin{equation}
G_i(\vartheta)\sim w_i\,P_1(\vartheta),\qquad g_i(\vartheta)\sim\frac{w_i}{\tau}\,\Psi(\vartheta),
\qquad\vartheta\to\infty .
\label{eq:runs_sub}
\end{equation}
\end{enumerate}
\end{lemma}

\noindent The runs of value $\xi_i$ alternate with runs of other values; a
run of value $\xi_i$ has the length $L$, and the mean length of a cycle is
$\tau/(1-w_i)+\tau/w_i$. Equation~\eqref{eq:runs} is the renewal--reward
formula for the age of the current run, and (ii) is the single-big-jump
property of geometric sums of subexponential variables~\cite{foss2013}: a long
run is most likely made of a single long epoch, so that its age has the
statistics of the age of a single epoch, and the fraction of time spent in
runs of value $\xi_i$ is $w_i$. The proof is in Appendix~\ref{app:clock}.

\paragraph{Singularities.} Let
$F_i(r):=\Pr\big[|x-x_i^*|<r,\ \xi=\xi_i\big]$ be the stationary probability
that $x$ lies within a distance $r$ of $x_i^*$ while the forcing holds the
value $\xi_i$, and let
\[
\vartheta_r:=\lambda_i^{-1}\ln(1/r)
\]
be the time needed to come within a distance $r$ of $x_i^*$ from a distance of
order one.

\begin{theorem}[Singularities at the frozen fixed points]
\label{thm:edge}
In the stable regime, let $\xi_i$ be an isolated atom of the jump law, with
weight $0<w_i<1$, and let $P_{\rm st}$ be the stationary density. As $r\to0$:
\begin{enumerate}[label=(\roman*)]
\item for subexponential waiting times,
\begin{equation}
F_i(r)\sim w_i\,P_1(\vartheta_r),
\qquad
P_{\rm st}(x_i^*+r)+P_{\rm st}(x_i^*-r)\sim\frac{w_i\,\Psi(\vartheta_r)}{\tau\,\lambda_i\,r} ;
\label{eq:edge_powerlaw}
\end{equation}
\item for Poissonian renewal, let $\eta_i:=(1-w_i)/(\lambda_i\tau)$ and
$C_i:=w_i\,\mathbb E\big[|h_{\xi_i}(x_{\rm s})|^{-\eta_i}\big]$, where
$x_{\rm s}$ is the state at the start of the current run of value $\xi_i$.
Then $F_i(r)\sim C_i\,r^{\eta_i}$ if $C_i<\infty$, which is always the case
for $\eta_i<1$; moreover $F_i(r)=O\big(r\ln(1/r)\big)$ if $\eta_i=1$ and
$F_i(r)=O(r)$ if $\eta_i>1$.
\end{enumerate}
\end{theorem}

\begin{inwords}
To be within a distance $r$ of $x_i^*$, the system must have followed the
frozen flow of $\xi_i$ for at least the time $\vartheta_r=\lambda_i^{-1}\ln(1/r)$,
since in the coordinate $h_{\xi_i}$ the distance decays exactly as
$e^{-\lambda_it}$. The probability of being that close is therefore the
probability that the current run of $\xi_i$ is at least that old: the
singularity of the stationary density at $x_i^*$ is a direct image of the
statistics of the run ages. An exponential law, as for Poissonian renewal,
gives a power of $r$, whereas a subexponential law gives the single-epoch
probability $P_1$ evaluated at $\lambda_i^{-1}\ln(1/r)$. The state at the
start of the run only shifts the clock by a random amount of order one, which
does not affect the asymptotics of a long-tailed law.
\end{inwords}

\noindent The proof is in Appendix~\ref{app:clock}. Let $x_{\rm s}$ be the
state at the start of the current run; then $F_i(r)$ is the average of $G_i$
over the shift of the clock, $\lambda_i^{-1}\ln|h_{\xi_i}(x_{\rm s})|$. This shift is
independent of the age of the run; its distribution has an exponential lower
tail, because the state at the end of an epoch with a different value has a
bounded density near $x_i^*$, and the long-tailed property of $G_i$ makes the
shift irrelevant. The statement on the density follows in the same way from
$g_i$. For Poissonian renewal, $G_i$ is exponential, and the shift multiplies
$r^{\eta_i}$ by the constant $C_i$, which is finite for $\eta_i<1$; at a
boundary fixed point the density of $x_{\rm s}$ vanishes at $x_i^*$, and $C_i$
can be finite also for $\eta_i\ge1$.

For subexponential waiting times this logarithmic clock has two consequences
that distinguish them from the Poissonian case. First, the density diverges
at \emph{every} frozen fixed point of an atom, interior or boundary, whatever
$\lambda_i$ and $w_i$, since $\Psi(\vartheta_r)/r\to\infty$ for a law that
decays more slowly than any exponential. For Poissonian renewal a power-law
divergence occurs only if $\eta_i<1$, i.e.\ $\lambda_i\tau>1-w_i$, whereas
$F_i(r)=O(r)$ for $\eta_i>1$: fixed points with slow frozen rates or small
weights are regular. Second, the shape of the
singularity is universal: $|x-x_i^*|^{-1}$ times a function of
$\ln(1/|x-x_i^*|)$ fixed by the tail of the waiting times alone. For power laws
$F_i(r)\propto[\ln(1/r)]^{-(\mu-2)}$, and for stretched exponentials
$F_i(r)\approx\exp\{-[\ln(1/r)/(\lambda_iT)]^\nu\}$, up to power-law factors in
$\ln(1/r)$. Even in the latter case the density diverges, since
$\exp[-c\ln^\nu(1/r)]$ decays more slowly than any power of $r$. The system
enters only through the position $x_i^*$ and the local rate $\lambda_i$, and the
jump law only through the weight $w_i$. When the extreme values of the jump
law are atoms, as for a discrete law, the edges of the support are such
boundary fixed points, and the stationary density does not vanish there, as it
can for Poissonian renewal, but diverges.

The asymptotic equivalences in Lemma~\ref{lem:runs}(ii), and hence in
Theorem~\ref{thm:edge}(i), are reached slowly for stretched exponentials. For
a geometric sum of stretched-exponential variables the single-big-jump regime
sets in only beyond a scale that grows with the number of
terms~\cite{bhARXIV2026}, and the ratio $G_i/(w_iP_1)$ approaches one only at
very long times: for $\nu=1/2$ it is $1.33$, $1.23$ and $1.10$ at
$\vartheta/T=30$, $100$ and $300$ for $w_i=1/4$, and $2.26$, $2.01$ and $1.38$
for $w_i=1/2$, whose runs contain more epochs
(Appendix~\ref{app:numerics}). Equation~\eqref{eq:edge_powerlaw} then holds, at accessible
distances, to logarithmic accuracy, with a prefactor of order one that
approaches its limit slowly.

\paragraph{Renewal sampling.} A renewal instant ends a typical epoch, whereas
a continuous-time observation more likely falls in a long one. Let
$F_i^{\rm R}(r)$ be the probability that, at a renewal instant, $x$ lies within
$r$ of $x_i^*$ and the epoch that ends there has the value $\xi_i$.

\begin{corollary}[Renewal sampling]
\label{cor:renewal}
Under the hypotheses of Theorem~\ref{thm:edge}(i),
\begin{equation}
F_i^{\rm R}(r)\sim\frac{w_i}{1-w_i}\,\Psi(\vartheta_r),
\qquad
\frac{F_i^{\rm R}(r)}{F_i(r)}\sim\frac{\Psi(\vartheta_r)}{(1-w_i)\,P_1(\vartheta_r)}\to0 .
\label{eq:edge_renewal}
\end{equation}
\end{corollary}

\noindent At a renewal instant the epoch that ends there is a typical one,
with density $\psi$, and so are the epochs before it: if it has the value
$\xi_i$, the time elapsed since the start of the run of value $\xi_i$ that
contains it is distributed as the length $L$ of Lemma~\ref{lem:runs}, with
tail $\Psi/(1-w_i)$, instead of following the age statistics $G_i$. For power laws
$\Psi(\vartheta)/P_1(\vartheta)\simeq(\mu-2)\tau/\vartheta$, and the power of
$\ln(1/r)$ is $\mu-1$ instead of $\mu-2$. The long epochs that build the peaks
at the frozen fixed points are therefore under-sampled at the renewal
instants, by the factor $\Psi/[(1-w_i)P_1]$, which for power laws is of order
$1/\ln(1/r)$: histograms of states at renewal instants, as in random-map
descriptions, underestimate the peaks of the physical density. For Poissonian
renewal the run length is exponential, and $F_i^{\rm R}=F_i$.

\paragraph{Continuous jump laws.} For a jump law with a density no value is
repeated, and the divergences of Theorem~\ref{thm:edge} disappear. What
survives of the heavy tails is the approach to zero at the edges of the
support.

\begin{theorem}[Edges of the support for continuous jump laws]
\label{thm:edge2}
In the stable regime, let the waiting times be subexponential. Let $p$ have a
density that is continuous and positive at the right end point $\xi_e$ of
its support, let $x^*$ be continuously differentiable near $\xi_e$, with
$x^{*\prime}(\xi_e)>0$ and $x^*(\xi)<x^*(\xi_e)$ for every other $\xi$ in the
support, and let $f_\xi(x)$ be twice continuously differentiable in $(x,\xi)$
near $(x_e,\xi_e)$, where $x_e:=x^*(\xi_e)$ is the upper edge of the support of
the stationary density. Let $\lambda_e:=\lambda(\xi_e)$. Then, as $r\to0$,
\begin{equation}
\Pr\big[x_e-x<r\big]\sim\frac{p(\xi_e)}{x^{*\prime}(\xi_e)}\;r\,
P_1\big(\lambda_e^{-1}\ln(1/r)\big).
\label{eq:edge_continuous}
\end{equation}
The analogous statement holds at the lower edge.
\end{theorem}

\noindent Equation~\eqref{eq:edge_continuous} says that the stationary density
near the edge is, on average over $(x_e-r,x_e)$,
\begin{equation}
P_{\rm st}(x)\simeq\frac{p(\xi_e)}{|x^{*\prime}(\xi_e)|}\,
P_1\Big(\lambda_e^{-1}\ln\frac1{|x-x_e|}\Big):
\label{eq:edge_density}
\end{equation}
the density vanishes at the edges of the support, but only as a power of
$1/\ln(1/|x-x_e|)$ for power-law waiting times. For Poissonian renewal the
same argument gives $|x-x_e|^{1/(\lambda_e\tau)}$. In the proof
(Appendix~\ref{app:clock}) the state can be close to $x_e$ only if the
current amplitude is close to $\xi_e$, at a distance of order $r$, and the
current epoch is old enough for the state to have come within $r$ of
$x^*(\xi)$; the first condition gives the factor
$p(\xi_e)\,r/|x^{*\prime}(\xi_e)|$, the second the factor $P_1$. Without
atoms, the long epochs bring the state close to fixed points $x^*(\xi)$ whose
density, the image $p(\xi)/|x^{*\prime}(\xi)|$ of the jump law, is smooth; near
the edge, the weight $P_1$ of a logarithmically long epoch makes the density
vanish much more slowly than the power of $|x-x_e|$ found for Poissonian
renewal.

\section{Unstable regime: tails without a Kesten exponent\label{sec:unstable}}

\begin{summary}
For heavy-tailed waiting times, when some frozen flows are unstable but the
dynamics is stable on average, the large values of the state are produced by a single long unstable epoch, during
which the logarithm of the state grows linearly in time. The stationary tails
then copy the single-epoch probability evaluated at a logarithm of the level:
they decay more slowly than any power, there is no Kesten exponent, and all
the moments of the state diverge, even when the waiting times have finite
moments of all orders.
\end{summary}

For a bounded jump law, an unbounded stationary support requires frozen flows
that push $x$ to infinity. We consider drifts that are linear at large $|x|$,
$f_\xi(x)\simeq-\lambda_\infty(\xi)\,x$ for $|x|\to\infty$. For linear systems
with multiplicative forcing, such as the LIMI/CAM model, the asymptotic rate
$\lambda_\infty$ coincides with the frozen rate $\lambda(\xi)$ of
Eq.~\eqref{eq:limi_frozen}, which is negative for the unstable frozen flows;
we consider this case first, writing $\lambda$ for both, and return to general
drifts in Result~\ref{res:tails}. If
$\lambda(\xi)<0$ for some values of $\xi$, $|x|$ grows exponentially during an
epoch with such a value, and $\ln|x|$ performs, at large $|x|$, a random walk
with increments $-\lambda(\xi_k)\theta_k$, which drifts towards small values
if $\tau\langle\lambda\rangle_\xi>0$. For Poissonian renewal and linear dynamics the
stationary density then has a power-law tail, with the Kesten exponent
$\kappa$ fixed by $\mathbb E[A^\kappa]=1$, where $A=e^{-\lambda(\xi)\theta}$ is
the multiplier over one epoch~\cite{bmCSF216,Kesten1973,gAAP1,bdm2016}. For
heavy-tailed waiting times this condition cannot be met:
$\mathbb E[A^\kappa]=\big\langle\int\psi(\theta)e^{-\kappa\lambda(\xi)\theta}
\mathrm d\theta\big\rangle_\xi$ diverges for every $\kappa>0$ as soon as
$\lambda(\xi)<0$ on a set of positive weight. For waiting times with
exponential tails, instead, $\mathbb E[A^\kappa]$ is finite for small $\kappa$,
and the tail is a power law, as in the Poissonian case.

\begin{theorem}[Single-big-epoch stationary tails]
\label{thm:tails}
Consider the LIMI/CAM model~\eqref{eq:limi} with a jump law of compact
support, such that $\lambda(\xi)<0$ on a set of positive weight and
$\langle\lambda\rangle_\xi>0$; $\lambda(\xi)$ may vanish on the support. Let the
waiting times have $\langle\theta^{1+\delta}\rangle<\infty$ for some $\delta>0$,
and let both $H=\Psi$ and $H=P_1$ satisfy
\begin{equation}
\text{(H1)}\quad\lim_{t\to\infty}\frac{H(t-c\ln t)}{H(t)}=1\ \ \text{for every }c>0,
\qquad
\text{(H2)}\quad\lim_{K\to\infty}\limsup_{t\to\infty}\frac{H(Kt)}{H(t)}=0 .
\label{eq:H12}
\end{equation}
Let
\begin{equation}
\bar F_{\rm R}(y):=\int_{\lambda(\xi)<0}p(\xi)\,\frac{|\lambda(\xi)|}{\langle\lambda\rangle_\xi}\,
P_1\big(y/|\lambda(\xi)|\big)\,\mathrm d\xi
\label{eq:FR}
\end{equation}
be such that $\bar F_{\rm R}/\bar F_{\rm R}(0)$ is the tail of a subexponential
distribution, and let
$\int_{\lambda<0}p\,P_1(y/|\lambda|)\,\mathrm d\xi\sim c\,\bar F_{\rm R}(y)$ as
$y\to\infty$, for some constant $c$. Then, in the stationary state, $x>-1/\beta$, and
as $X\to\infty$
\begin{equation}
\Pr_{\rm R}\big[x>X\big]\sim\bar F_{\rm R}(\ln X),\qquad
\Pr\big[x>X\big]\sim\int_{\lambda(\xi)<0}p(\xi)\,
\Big(1+\frac{|\lambda(\xi)|}{\langle\lambda\rangle_\xi}\Big)
P_1\big(|\lambda(\xi)|^{-1}\ln X\big)\,\mathrm d\xi,
\label{eq:tails}
\end{equation}
where $\Pr_{\rm R}$ refers to sampling at the renewal instants and $\Pr$ to
continuous-time sampling. For a single unstable atom $\xi_i$ the second
expression is $w_i(1+|\lambda_i|/\langle\lambda\rangle_\xi)P_1(|\lambda_i|^{-1}\ln X)$.
In particular, every moment $\langle|x|^q\rangle$, $q>0$, diverges.
\end{theorem}

\noindent Condition (H1) is a long-tailed property with respect to
logarithmic shifts, and (H2) excludes slowly varying tails; both hold for
power-law waiting times with $\mu>2$ and for stretched-exponential ones. They
are needed because $\lambda(\xi)$ may vanish on the support, as for the
uniform law of Section~\ref{sec:limi}, which is unstable for $\xi>2/3$: during
an unstable epoch with small $|\lambda|$, $u$ first grows linearly in time and
only later exponentially. Lemma~\ref{lem:marginal} shows that such marginal
amplitudes do not change the tail, because they contribute only through
$P_1(\ln X/|\lambda|)$ with small $|\lambda|$. If $|\lambda|\ge\lambda_0>0$ on
the support, then $B_k\le\max(1,\gamma/\lambda_0)\max(1,A_k)$ in the notation
below, the logarithmic correction becomes a shift of order one, and the
long-tailed property of $\Psi$ and $P_1$ can replace (H1) and (H2). The remaining hypotheses hold for power-law waiting times with
$\mu>2$, for which $\bar F_{\rm R}$ is regularly varying, also for a continuum
of unstable values; and for stretched-exponential ones with a finite number of
unstable atoms, or with a density continuous and positive at the most
unstable amplitude, an end point of its support with $\lambda'\ne0$, for
which $\bar F_{\rm R}(y)$ is asymptotic to a constant times
$y^{1-2\nu}\exp\{-[y/(\Lambda T)]^\nu\}$, with $\Lambda$ the largest $|\lambda|$
of the unstable values (Laplace's method). Both tails are
subexponential~\cite{foss2013}. For power laws
$\Pr[x>X]\propto(\ln X)^{-(\mu-2)}$, and for stretched exponentials, with a
single unstable atom,
$\Pr[x>X]\approx\exp\{-[\ln X/(|\lambda_i|T)]^\nu\}$.

\begin{inwords}
When some frozen flows are unstable, a large value of $x$ is produced by a
single long epoch with an unstable value, during which $\ln x$ grows linearly
in time. Two such epochs contribute. The first is a long unstable epoch in the
past, after which $\ln x$ comes back with the mean drift $\langle\lambda\rangle_\xi$:
the time spent above $\ln X$ after an excursion is $|\lambda|/\langle\lambda\rangle_\xi$
times the time spent above it during the excursion, and the probability that
the last renewal finds the system above $\ln X$ is $\bar F_{\rm R}$. The second
is the current epoch, if it is unstable and older than $|\lambda|^{-1}\ln X$,
with probability $P_1$. The tail of the stationary law of $\ln x$ thus copies
the tail of the ages of single epochs: there is no Kesten exponent, and all
the moments of $x$ diverge.
\end{inwords}

\noindent The proof (Appendix~\ref{app:tails}) works with the variable
$u=1+\beta x>0$, which obeys the random affine recursion
$u_{k+1}=A_ku_k+B_k$, with the multiplier $A_k$ of Section~\ref{sec:setting} and
$B_k=\gamma\int_0^{\theta_k}e^{-\lambda(\xi_k)s}\,\mathrm ds>0$ for every value of
$\xi_k$. For such
recursions with a subexponential integrated tail of $\ln A$, the tail of the
stationary law is known~\cite{dSPA126}, in contrast with the power laws of the
Cram\'er case~\cite{Kesten1973,gAAP1,bdm2016}; this gives $\Pr_{\rm R}$. The
continuous-time tail follows from the age--flow
representation~\eqref{eq:palm}: $\ln u_{\rm st}$ is $\ln u_{\rm R}$ plus the
independent increment $-\lambda(\xi)a$ of the current epoch, and the tail of
the sum of two independent variables with comparable subexponential tails is
the sum of their tails~\cite{foss2013}.

For nonlinear drifts that are linear at large $|x|$ the same mechanism applies,
since only the large values matter.

\begin{result}[Unstable tails for general drifts]
\label{res:tails}
Let the frozen flows satisfy
$f_\xi(x)=-\lambda_\infty(\xi)\,x\,[1+O(1/\ln|x|)]$ for $|x|\to\infty$, and let the hypotheses of Theorem~\ref{thm:tails} on $p$,
$\lambda$ and $\psi$ hold with $\lambda_\infty$ in place of $\lambda$. Then
$\Pr[|x|>X]$ is given by the second expression in Eq.~\eqref{eq:tails}, with
$\lambda_\infty$ in place of $\lambda$.
\end{result}

\noindent\emph{Derivation.} At large $|x|$,
$\mathrm d\ln|x|/\mathrm dt=-\lambda_\infty(\xi)[1+O(1/\ln|x|)]$, so that
$\ln|x|$ follows the random walk of Theorem~\ref{thm:tails} up to a shift, of
order $\ln\ln X$, of the time needed to reach $\ln X$, which does not matter by
condition (H1); for power-law waiting times a correction $o(1)$ in the drift
would suffice, $P_1$ being regularly varying. The bounded region of the
state space acts as a reflecting barrier that only shifts $\ln|x|$ by an
amount of order one, which does not affect long-tailed asymptotics. $\square$

\medskip
Equation~\eqref{eq:tails} shows how several unstable values, or a continuum of
them, combine, and the answer depends on the class of waiting times.
\begin{itemize}
\item \emph{Power laws.} For $|\lambda|$ bounded on the support of $p$, since
$P_1$ is regularly varying,
$P_1(\ln X/|\lambda|)\simeq(|\lambda|/\langle\lambda\rangle_\xi)^{\mu-2}
P_1(\ln X/\langle\lambda\rangle_\xi)$ for $X\to\infty$, and
\begin{equation}
\Pr\big[x>X\big]\simeq P_1\Big(\frac{\ln X}{\langle\lambda\rangle_\xi}\Big)
\int_{\lambda(\xi)<0}p(\xi)\,
\Big(1+\frac{|\lambda(\xi)|}{\langle\lambda\rangle_\xi}\Big)
\Big(\frac{|\lambda(\xi)|}{\langle\lambda\rangle_\xi}\Big)^{\mu-2}\mathrm d\xi .
\label{eq:tails_powerlaw}
\end{equation}
All the unstable values contribute at the same order. The decay
$(\ln X)^{-(\mu-2)}$ is universal, also for continuous jump laws, and the jump
law and the dynamics enter only the prefactor, through an average over the
unstable values with weight $(1+|\lambda|/\langle\lambda\rangle_\xi)\,
|\lambda|^{\mu-2}$.
\item \emph{Stretched exponentials.} $P_1(\ln X/|\lambda|)$ decays as
$\exp[-(\ln X/(|\lambda|T))^\nu]$, and the most unstable value,
$\Lambda:=\max_{\lambda(\xi)<0}|\lambda(\xi)|$, attained at $\xi_m$, dominates
exponentially. For an atom at $\xi_m$, Eq.~\eqref{eq:tails} reduces to that
atom. For a density $p$ continuous and positive at an end point $\xi_m$ of its
support, with $\lambda'(\xi_m)\ne0$, Laplace's method gives
\begin{equation}
\Pr\big[x>X\big]\simeq p(\xi_m)\Big(1+\frac{\Lambda}{\langle\lambda\rangle_\xi}\Big)
\frac{\Lambda}{\nu\,|\lambda'(\xi_m)|}\Big(\frac{\Lambda T}{\ln X}\Big)^{\nu}
P_1\big(\Lambda^{-1}\ln X\big),
\label{eq:tails_sexp}
\end{equation}
a factor $(\ln X)^{-\nu}$ smaller than for an atom: the tail analogue of
Theorem~\ref{thm:edge2}. The approach to this form is slow, with relative
corrections of order $(\ln X)^{-\nu}$: for the uniform law of
Section~\ref{sec:limi} and $\nu=1/2$, the ratio between the right-hand side
of Eq.~\eqref{eq:tails} and Eq.~\eqref{eq:tails_sexp} is $0.73$, $0.89$ and
$0.96$ at $\ln X=10^2$, $10^3$ and $10^4$, and Section~\ref{sec:limi} compares
the simulations with Eq.~\eqref{eq:tails}.
\end{itemize}
For Poissonian renewal and linear dynamics, and as long as $|\lambda(\xi)|$ is
bounded on the support of $p$, all the unstable values enter instead the
Kesten condition, and the tail remains a power law.

\section{Discrete approximations of a continuous jump law\label{sec:atoms}}

\begin{summary}
A continuous jump law can be replaced by its Gauss quadrature with $N$ atoms,
which reproduces exactly the correlation functions of the forcing up to order
$2N-1$. The supports of the resulting stationary densities fill the true one
from inside, but for heavy-tailed waiting times each atom carries a divergent
peak, and the stationary law converges to the true one, in Kolmogorov
distance, no faster than $1/N$, up to slowly varying factors.
\end{summary}

As in the Poissonian case, under amplitude--duration factorization a
continuous jump law can be replaced by a discrete one with $N$ atoms, chosen as
its Gauss quadrature. Since the renewal weights of Paper~I do not depend on
the jump law, each surrogate is a genuine renewal process, with the same
waiting times, and it reproduces exactly all the multi-time correlations of
the forcing up to order $2N-1$, for any waiting-time law~\cite{bmCSF216,bmP1}.
This is a property of the forcing, and it holds for any
system~\eqref{eq:SDE}. The frozen fixed points of the surrogates, and hence the
supports of their stationary densities, do not depend on $\psi$; as $N$ grows
they fill the support of the continuous law from inside. What depends on
$\psi$ is how fast the surrogate densities approach the true one. By
Theorem~\ref{thm:edge}, for subexponential waiting times each of the $N$ atoms
carries a divergent peak, which the continuous law does not have, its
stationary density being bounded in the interior of the support
(Lemma~\ref{lem:bounded} in Appendix~\ref{app:atoms}), and whose weight within a distance $r$ of the fixed
point decays only as $w_iP_1(\lambda_i^{-1}\ln(1/r))$.

\begin{proposition}[Lower bound for discrete approximations]
\label{prop:atoms}
In the stable regime, let $p$ have a bounded density, let $x^*$ be
continuously differentiable with $x^{*\prime}$ bounded away from zero on the
support of $p$, and let $\psi$ be non-increasing, as for all the waiting-time
laws considered here. Let $p_N=\sum_kw_k\delta_{\xi_k}$ be a discrete jump law
with atoms in the support of $p$, and
let $d_N$ be the Kolmogorov distance between the continuous-time stationary
laws driven by $p$ and by $p_N$, with the same waiting times. Then there are
constants $c,h_{\max}>0$, independent of $N$, such that, for every atom $\xi_k$ whose
fixed point lies in a fixed compact subset of the interior of the support,
\begin{equation}
d_N\ge\frac12\sup_{r>0}\Big[w_k\,P_1\big(\lambda(\xi_k)^{-1}\ln(h_{\max}/r)\big)-c\,r\Big].
\label{eq:atoms_bound}
\end{equation}
For Gauss quadratures, whose weights near an interior amplitude $\bar\xi$ are of
order $1/N$, this gives, with $\lambda=\lambda(\bar\xi)$ and some $c'>0$, for
large $N$:
$d_N\ge c'N^{-1}P_1(2\lambda^{-1}\ln N)$ for subexponential waiting times, i.e.\
$1/N$ times a slowly varying function of $N$; and
$d_N\ge c'N^{-1}P_1(\lambda^{-1}\ln N)$ for power-law waiting times and for
stretched-exponential ones with $\nu\le1/2$. For power laws $d_N$ cannot decay
faster than $N^{-1}(\ln N)^{-(\mu-2)}$.
\end{proposition}

\noindent The first term in the bracket is a lower bound on the probability
that the surrogate state lies within a distance of order $r$ of $x^*(\xi_k)$,
given by the current epoch alone; the second is an upper bound on the same
probability for the continuous law, whose stationary density is bounded in the
interior of the support. For Poissonian renewal $P_1(\lambda^{-1}\ln N)=N^{-1/(\lambda\tau)}$, and the bound allows a
faster convergence. The peaks of the surrogates, which the continuous law does
not have, are thus the obstruction to a fast convergence: a discrete
approximation that reproduces the correlation functions of the forcing to high
order still reproduces poorly the fine structure of the stationary density.

\section{The LIMI/CAM model: numerical tests\label{sec:limi}}

\begin{summary}
For the LIMI/CAM model the frozen flows, fixed points and rates are explicit,
and the stationary state can be computed without time discretization. The
predicted peaks, edges and unstable tails are confirmed, as is the slow
convergence of discrete approximations of a continuous jump law. For
stretched-exponential waiting times the decay rates are reproduced, but the
prefactors approach their asymptotic values slowly.
\end{summary}

The frozen flows of the LIMI/CAM model~\eqref{eq:limi} are linear, with the
fixed points and rates~\eqref{eq:limi_frozen}, so that the local and the
asymptotic rates coincide, $\lambda_\infty=\lambda$, and $h_\xi(x)=x-x^*(\xi)$.
Sampled at the renewal
instants, the dynamics is the random affine recursion of
Section~\ref{sec:setting}. For Poissonian renewal and a jump law with bounded
support the Kesten condition of Section~\ref{sec:unstable} reads, in the
unstable regime, $\langle1/(1+\kappa\lambda(\xi)\tau)\rangle_\xi=1$~\cite{bmCSF216}.
Waiting times are Pareto/Manneville with $\mu=2.5$ and $3.5$ and $T=1$,
stretched exponential with $\nu=1/2$ and $T=1$, or exponential with $\tau=1$.

\begin{figure}[t]
\centering
\includegraphics[width=0.7\textwidth]{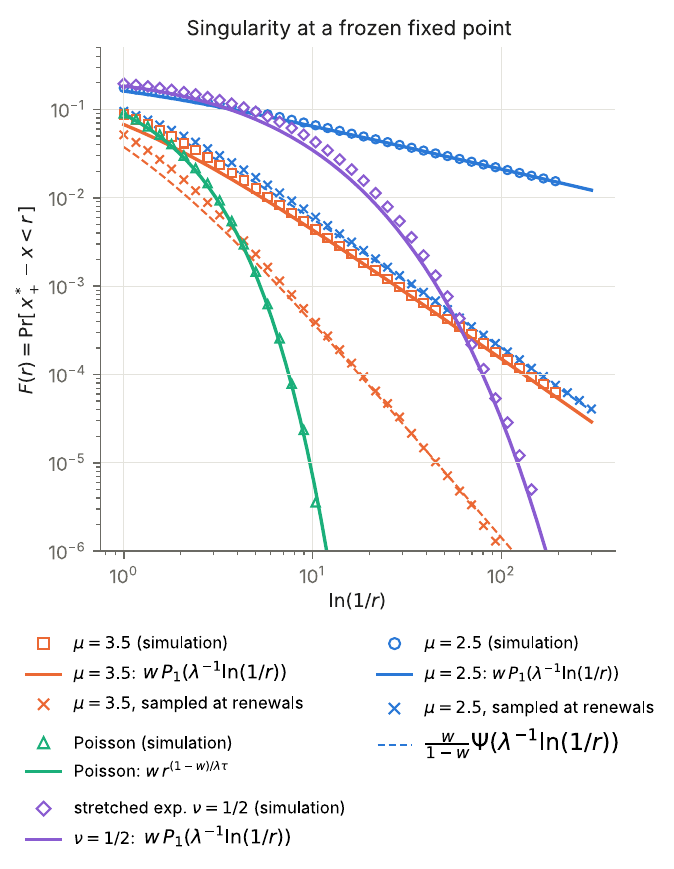}
\caption{Singularity of the stationary density at a frozen fixed point, for
the LIMI/CAM model~\eqref{eq:limi} with $\gamma=1$, $\epsilon=0.5$,
$\beta=0.4$ and three-state jumps $\xi\in\{-\sqrt2,0,\sqrt2\}$ with weights
$\{1/4,1/2,1/4\}$. $F(r)$ is the probability of being within $r$ of the upper
fixed point $x_+^*=x^*(\sqrt2)\simeq0.986$, whose weight is $w=1/4$ and whose
local rate is $\lambda=\lambda(\sqrt2)=\gamma-\epsilon\beta\sqrt2\simeq0.717$; it
coincides with $F_i(r)$ of Theorem~\ref{thm:edge} up to terms of higher order
in $r$, since the other values of the forcing move the state away from
$x_+^*$.
Waiting times: Pareto/Manneville with $\mu=2.5$ and $3.5$; stretched
exponential with $\nu=1/2$; in both cases $T=1$; Poissonian with $\tau=1$. Open
symbols: simulations in continuous time; crosses: the same probability at the
renewal instants, computed exactly from the affine recursion. Solid lines:
Eq.~\eqref{eq:edge_powerlaw} and, for Poissonian renewal, $w\,r^\eta$, with
$\eta=(1-w)/(\lambda\tau)=1.046$, which differs from the asymptote $Cr^\eta$ of
Theorem~\ref{thm:edge}(ii), $C=1.07\,w$, by the factor $1.07$; dashed lines:
Eq.~\eqref{eq:edge_renewal}.}
\label{fig:frozen_a}
\end{figure}

\paragraph{Singularities.} Figure~\ref{fig:frozen_a} tests
Theorem~\ref{thm:edge} at the upper fixed point of the three-state law
$\xi\in\{-\sqrt2,0,\sqrt2\}$, with weights $\{1/4,1/2,1/4\}$ ($\gamma=1$,
$\epsilon=0.5$, $\beta=0.4$), which is regular for Poissonian renewal with
$\tau=T$, since $\lambda_+\tau=0.717<1-w=3/4$: $\eta=1.046$, and the density
of $x_{\rm s}$ vanishes at this boundary fixed point, so that
Theorem~\ref{thm:edge}(ii) gives $F(r)\sim Cr^\eta$ with $C=1.07\,w$,
computed from $2\times10^6$ samples of the affine recursion. The ratio
between $F_i(r)$, computed from $2\times10^7$ continuous-time samples of
Eq.~\eqref{eq:palm}, and $w_iP_1(\lambda_i^{-1}\ln(1/r))$ approaches one as
$\ln(1/r)$ grows, with an excess that decreases approximately as
$1/\ln(1/r)$, as expected from the shift of the logarithmic clock: for
$\mu=2.5$ it is $1.02$--$1.16$ for the three atoms at $\ln(1/r)=16$ and
$1.00$--$1.01$ at $\ln(1/r)=224$; for $\mu=3.5$ it is $0.96$--$1.04$ at
$\ln(1/r)=224$, within the statistical errors of $2$--$3\%$. Sampling at
the renewal instants gives a faster decay (crosses in Fig.~\ref{fig:frozen_a}),
as predicted by Corollary~\ref{cor:renewal}. We computed the renewal-sampled
statistics without time discretization, by iterating the affine recursion
($2\times10^7$ samples). For $\mu=2.5$ the ratio between $F_i^{\rm R}$ and
Eq.~\eqref{eq:edge_renewal} is $1.03$--$1.05$ for the three atoms at
$\ln(1/r)=300$, with statistical errors of $2$--$4\%$. At the upper fixed point,
weighted fits of $F^{\rm R}$ and $F$ as powers of $1/\ln(1/r)$ for
$20\le\ln(1/r)\le100$ give the exponents $1.51\pm0.01$ and $0.501\pm0.001$
for $\mu=2.5$, against the asymptotic values $3/2$ and $1/2$, and
$2.58\pm0.05$ and $1.499\pm0.007$ for $\mu=3.5$ (asymptotically $5/2$ and
$3/2$). Histograms built from the
affine recursion therefore underestimate the singular peaks, by a factor that
grows as $\ln(1/r)$. For stretched-exponential waiting times the simulated
$F_i(r)$ follows the predicted decay over three decades (diamonds in
Fig.~\ref{fig:frozen_a}). Its ratio to $w_iP_1(\lambda_i^{-1}\ln(1/r))$ is
between $1.1$ and $1.4$ for the outer atoms and grows up to $2.4$ for the
central one, whose runs contain more epochs: this is the slow onset of the
single-big-jump regime for geometric sums of stretched-exponential
variables~\cite{bhARXIV2026}, discussed after Theorem~\ref{thm:edge}.

\begin{figure}[t]
\centering
\includegraphics[width=0.7\textwidth]{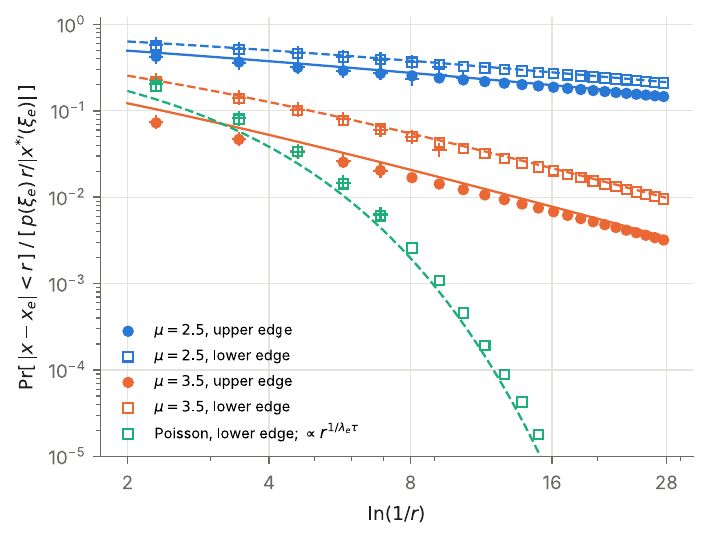}
\caption{Approach to the edges of the support for uniform jumps on
$[-\sqrt3,\sqrt3]$, for the LIMI/CAM model~\eqref{eq:limi} with $\gamma=1$,
$\epsilon=0.5$ and $\beta=0.4$: probability of being within $r$ of the upper
edge $x_e=1.325$ (filled symbols) or of the lower edge $x_e=-0.643$ (open
symbols), divided by $p(\xi_e)\,r/|x^{*\prime}(\xi_e)|$. Symbols: integration of
Eq.~\eqref{eq:palm} over $\xi$ near $\xi_e$; plus signs: direct samples of
Eq.~\eqref{eq:palm}, for $r\ge10^{-4}$. Lines: Eq.~\eqref{eq:edge_continuous}
for Pareto/Manneville waiting times with $\mu=2.5$ and $3.5$ ($T=1$), solid at
the upper edge and dashed at the lower edge; for Poissonian renewal
($\tau=1$), the power law $\propto r^{1/(\lambda_e\tau)}$ at the lower edge.}
\label{fig:atoms_c}
\end{figure}

\paragraph{Continuous jump laws.} For uniform jumps on $[-\sqrt3,\sqrt3]$,
with the same $\gamma$, $\epsilon$ and $\beta$, the edges of the support are
$x_e=1.325$ ($\lambda_e=0.654$, $p(\xi_e)/|x^{*\prime}(\xi_e)|=0.247$) and
$x_e=-0.643$ ($\lambda_e=1.346$, $p(\xi_e)/|x^{*\prime}(\xi_e)|=1.047$).
Figure~\ref{fig:atoms_c} compares $\Pr[|x-x_e|<r]$ with
Eq.~\eqref{eq:edge_continuous} for $r$ between $10^{-1}$ and $10^{-12}$. For
$r\ge10^{-4}$ we used $10^7$ direct samples of Eq.~\eqref{eq:palm}; for all $r$
we also integrated Eq.~\eqref{eq:palm} over $\xi$ near $\xi_e$, averaging over
$2\times10^6$ samples of $(x_{\rm R},a)$, and the two agree where both are
available. The ratio to Eq.~\eqref{eq:edge_continuous} is $0.90$--$0.96$ (upper
edge) and $0.93$--$0.97$ (lower edge) for $\mu=2.5$, and $0.70$--$0.91$ and
$0.93$--$0.96$ for $\mu=3.5$. It approaches one slowly, as expected from the
$O(1/\ln(1/r))$ corrections. For Poissonian renewal with $\tau=T$ the local
exponent of $\Pr[|x-x_e|<r]/r$ at the lower edge is $0.745$, against
$1/(\lambda_e\tau)=0.743$. With heavy-tailed waiting times the uniform-driven
density therefore vanishes at the edges of its support only logarithmically;
with Poissonian waiting times it vanishes as a power, with exponent
$1/(\lambda_e\tau)=1.53$ at the upper edge.

\begin{figure}[t]
\centering
\includegraphics[width=\textwidth]{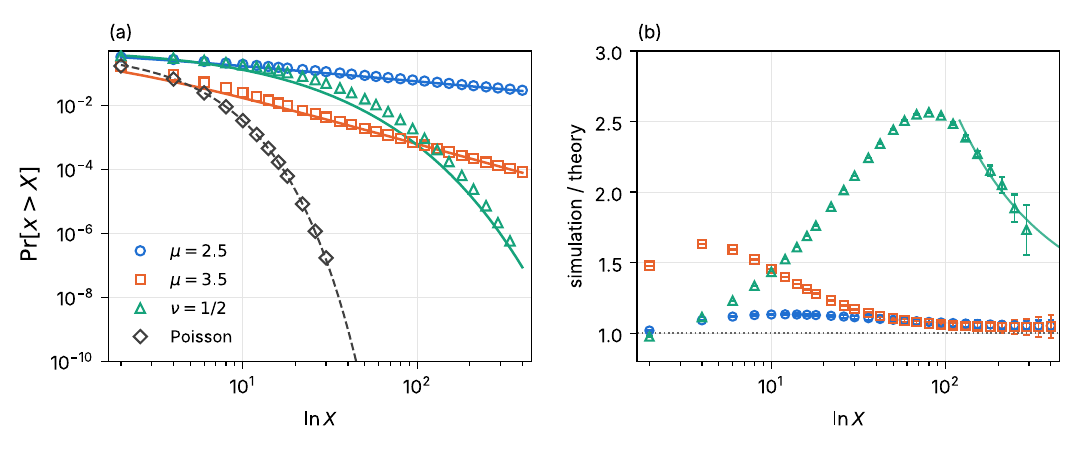}
\caption{Stationary tails in the unstable regime, for the LIMI/CAM model with
$\gamma=1$, $\epsilon=1$, $\beta=1.5$ and the three-state jump law of
Fig.~\ref{fig:frozen_a}: only $\xi=\sqrt2$, with weight $1/4$, is unstable,
with $|\lambda|=1.12$, and $\langle\lambda\rangle_\xi=1$. (a)~$\Pr[x>X]$ against
$\ln X$, from long single trajectories with exact integration over each epoch
(symbols; the statistical errors, shown in (b), are smaller than the symbols).
Lines: Eq.~\eqref{eq:tails} for Pareto/Manneville waiting times with $\mu=2.5$
and $3.5$ and for stretched-exponential waiting times with $\nu=1/2$ ($T=1$);
for Poissonian renewal ($\tau=1$), the Kesten law $X^{-\kappa}$ with $\kappa=0.5$
(dashed, through one data point). (b)~Ratio between the simulated tails and
Eq.~\eqref{eq:tails}, with statistical errors; the thin line is the fit
$\exp[c(\ln X)^{-1/2}]$, $c=10.1$, for $\nu=1/2$ and $\ln X\ge128$.}
\label{fig:tails3}
\end{figure}

\paragraph{Tails.} We computed the stationary tails in the unstable regime
from long single trajectories, integrating exactly, epoch by epoch, the time
spent above each level (Appendix~\ref{app:numerics}). This avoids the time
discretization, and the initial transient is negligible, whereas for an
ensemble of trajectories started from a given state it is very long for
$\mu=2.5$, because the tail at large $\ln X$ is built by rare long epochs whose
effect persists for a time of order $\ln X$.
Figure~\ref{fig:tails3} shows the tails for the three-state law with
$\epsilon=1$ and $\beta=1.5$, for which $\lambda=3.12$, $1$ and $-1.12$, so that
only $\xi=\sqrt2$, with weight $1/4$, is unstable, and
$\langle\lambda\rangle_\xi=1$. The simulated tails follow
Eq.~\eqref{eq:tails} over the whole range (Fig.~\ref{fig:tails3}a): for
Pareto/Manneville waiting times they decay as $(\ln X)^{-(\mu-2)}$ up to
$\ln X=400$, i.e.\ $X\approx10^{174}$. The ratio to Eq.~\eqref{eq:tails}
decreases towards one (Fig.~\ref{fig:tails3}b): for $\mu=2.5$ it is $1.13\pm0.01$ at
$\ln X=20$, $1.07\pm0.02$ at $\ln X=100$ and $1.05\pm0.04$ at $\ln X=400$; for
$\mu=3.5$ it is $1.25$, $1.06\pm0.02$ and $1.05\pm0.08$. We expect the
corrections to be dominated, as for the singularities, by the shift of the
logarithmic clock by the state at the start of the long epoch
(Lemma~\ref{lem:shift}); their relative size is then set by the logarithmic
derivative of $P_1$ at $\ln X/|\lambda|$, which decreases as $1/\ln X$ for
power laws, but only as $(\ln X)^{-1/2}$ for stretched exponentials with
$\nu=1/2$. For the latter the decay of the tail is reproduced over five
decades, but the ratio first grows, up to $2.57$ at $\ln X\approx80$, and then
decreases, to $1.85\pm0.11$ at $\ln X=256$. For $\ln X\ge128$ its logarithm
decreases as $(\ln X)^{-1/2}$, with $\ln(\text{ratio})\simeq10.1\,(\ln X)^{-1/2}$
(thin line in Fig.~\ref{fig:tails3}b); extrapolated, this gives a ratio within
$10\%$ of one only for $\ln X\approx10^4$. This is the slow onset of the
single-big-jump regime already observed for the singularities. For Poissonian
renewal the tail is a power law, $\Pr[x>X]\propto X^{-\kappa}$, with
$\kappa=0.500\pm0.001$ fitted for $6\le\ln X\le20$, against the Kesten exponent
$\kappa=1/2$, which is exact for these parameters.

\begin{figure}[t]
\centering
\includegraphics[width=\textwidth]{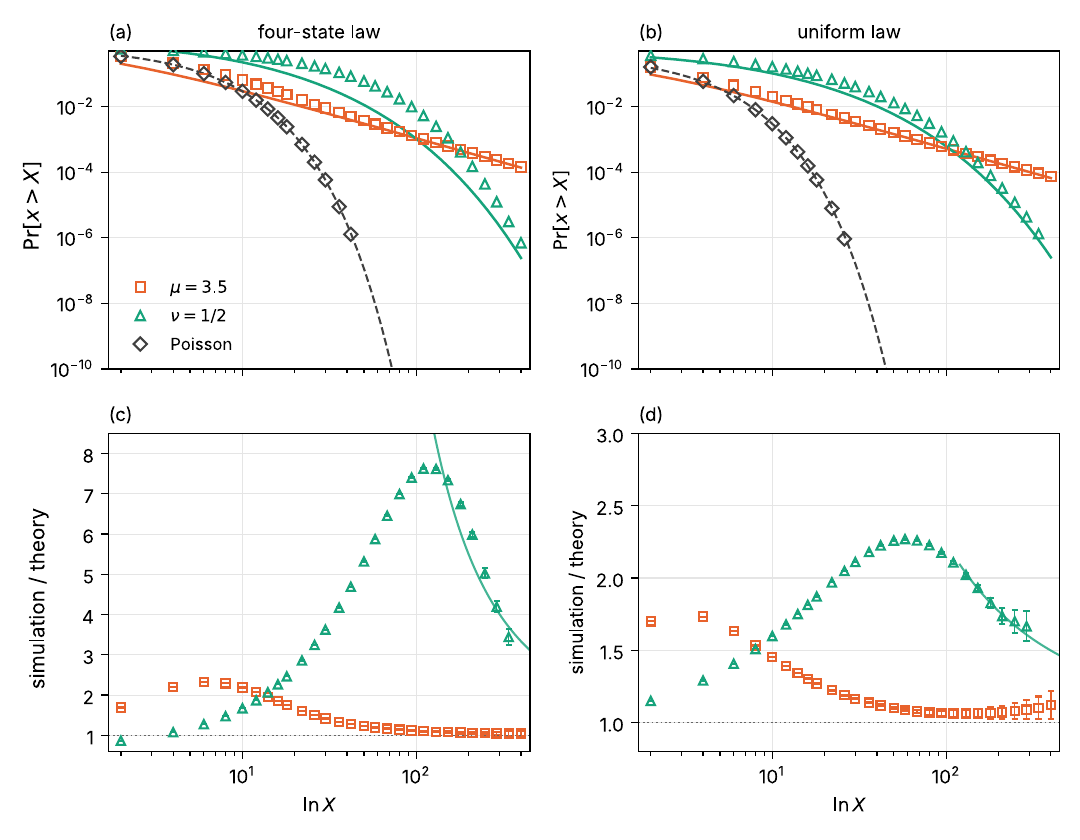}
\caption{Stationary tails in the unstable regime with several unstable values,
LIMI/CAM model with $\gamma=1$, $\epsilon=1$, $\beta=1.5$, $T=1$. (a),(c)~Four-state
law $\xi\in\{\pm1.2,\pm1.5\}$, equal weights, two unstable atoms. (b),(d)~Uniform
law on $[-\sqrt3,\sqrt3]$. (a),(b)~Symbols: long single trajectories with exact
integration over each epoch; lines: Eq.~\eqref{eq:tails} for Pareto/Manneville
waiting times with $\mu=3.5$ and for stretched-exponential ones with $\nu=1/2$,
and the Kesten law for Poissonian renewal ($\tau=1$; dashed, through one data
point), with $\kappa=0.311$ and $0.490$. (c),(d)~Ratio between the simulated
tails and Eq.~\eqref{eq:tails}, with statistical errors; thin lines: fits
$\exp[c(\ln X)^{-1/2}]$ for $\nu=1/2$ and $\ln X\ge128$, with $c=24$ and $8.1$.}
\label{fig:tails2}
\end{figure}

\paragraph{Several unstable values.} Figure~\ref{fig:tails2} tests
Eq.~\eqref{eq:tails} beyond a single unstable atom, with $\epsilon=1$ and
$\beta=1.5$. The first law has four atoms, $\xi\in\{\pm1.2,\pm1.5\}$ with equal
weights, two of which are unstable ($\lambda=-0.8$ and $-1.25$); for $\mu=3.5$
they contribute $29\%$ and $71\%$ of the prefactor of
Eq.~\eqref{eq:tails_powerlaw}. The second is the uniform law on
$[-\sqrt3,\sqrt3]$, unstable for $\xi>2/3$, with $\lambda\in[-1.60,0)$: the
frozen rate vanishes inside the support. This case is covered by
Theorem~\ref{thm:tails}, because the marginal amplitudes, with small
$|\lambda|$, contribute to the tail only through $P_1(\ln X/|\lambda|)$
(Lemma~\ref{lem:marginal}); for $\mu=3.5$ the tail of $\ln(A\vee B)$ computed
by quadrature differs from that of $\ln A$ by $0.14\%$ at $\ln X=100$. For $\mu=3.5$ the ratio to
Eq.~\eqref{eq:tails} decreases as for a single unstable atom
(Fig.~\ref{fig:tails2}c,d): from $1.68$ at $\ln X=20$ to $1.11\pm0.01$ at
$\ln X=100$ and $1.05\pm0.04$ at $\ln X=300$ for the four-state law, and from
$1.25$ to $1.06\pm0.02$ and $1.09\pm0.07$ for the uniform law. For the four-state
law either atom alone would account for only $71\%$ or $29\%$ of the simulated
tail: both unstable values contribute at the same order, as stated after
Eq.~\eqref{eq:tails_powerlaw}. For $\nu=1/2$ the approach is again slow, and
slower for the four-state law, in which the ratio grows up to $7.7$ at
$\ln X\approx120$ before decreasing, to $4.0\pm0.1$ at $\ln X=300$; for the
uniform law it grows up to $2.27$ at $\ln X\approx60$ and decreases to
$1.66\pm0.12$ at $\ln X=300$. In both cases, for $\ln X\ge128$,
$\ln(\text{ratio})$ decreases approximately as $(\ln X)^{-1/2}$, with
coefficients $24$ and $8.1$ (thin lines). For Poissonian renewal the exponents
fitted for $6\le\ln X\le20$ are $0.3113\pm0.0002$ and $0.494\pm0.002$, against
the Kesten exponents $0.3113$ and $0.4905$.

\begin{figure}[t]
\centering
\includegraphics[width=\textwidth]{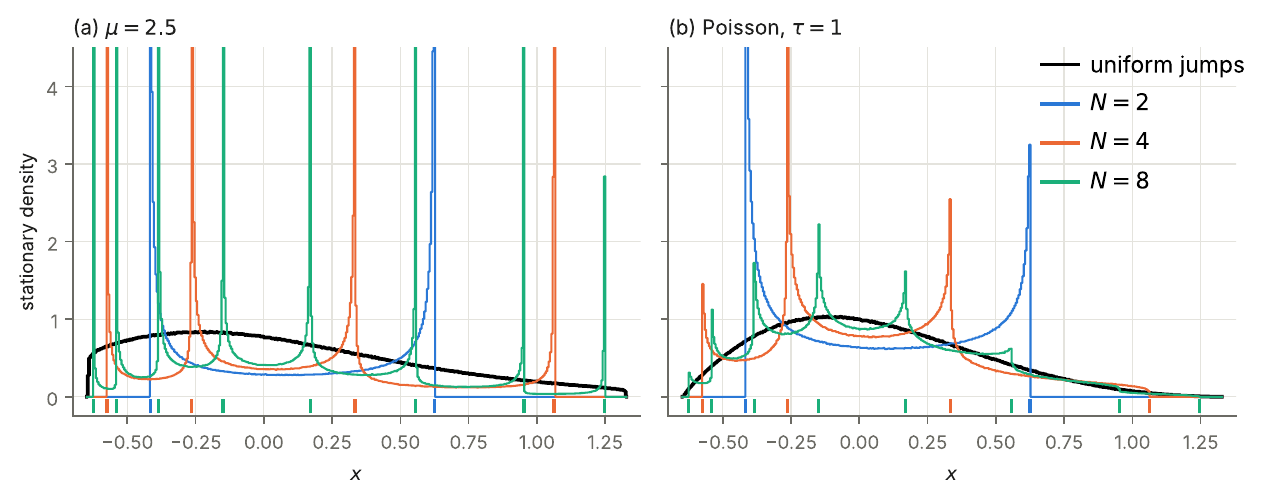}
\caption{Stationary density of the LIMI/CAM model~\eqref{eq:limi} with
$\gamma=1$, $\epsilon=0.5$ and $\beta=0.4$, driven by uniform jumps on
$[-\sqrt3,\sqrt3]$ (black) and by their $N$-point Gauss surrogates, $N=2$, $4$
and $8$. (a)~Pareto/Manneville waiting times with $\mu=2.5$ and $T=1$.
(b)~Poissonian waiting times with $\tau=1$. The ticks on the horizontal axis
mark the frozen fixed points of the surrogate atoms. The uniform-driven density
is supported on $[x^*(-\sqrt3),x^*(\sqrt3)]=[-0.643,1.325]$.}
\label{fig:atoms_ab}
\end{figure}

\begin{figure}[t]
\centering
\includegraphics[width=0.7\textwidth]{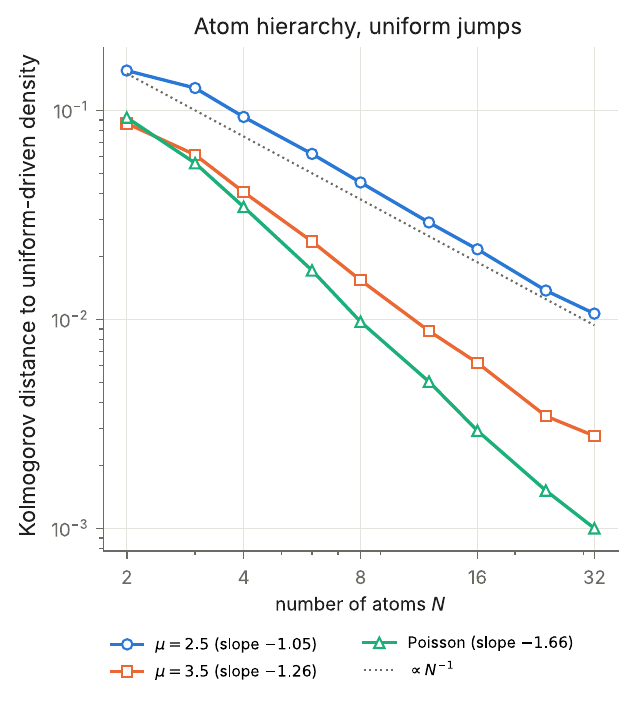}
\caption{Atom hierarchy for the LIMI/CAM model with $\gamma=1$,
$\epsilon=0.5$ and $\beta=0.4$: Kolmogorov distance between the stationary
density driven by uniform jumps on $[-\sqrt3,\sqrt3]$ and the one driven by its
$N$-point Gauss surrogate, for Pareto/Manneville waiting times with $\mu=2.5$
and $3.5$ ($T=1$) and for Poissonian renewal ($\tau=1$). The slopes in the
legend are fits for $N\ge8$; the dotted line, $\propto N^{-1}$, is a guide to
the eye.}
\label{fig:frozen2}
\end{figure}

\paragraph{Atom hierarchy.} For uniform jumps with $\gamma=1$, $\epsilon=0.5$,
$\beta=0.4$ the supports of the Gauss surrogates are $[-0.417,0.625]$,
$[-0.529,0.917]$, $[-0.574,1.063]$, $[-0.610,1.193]$, $[-0.624,1.246]$ for
$N=2,3,4,6,8$, against the exact $[-0.643,1.325]$. Figure~\ref{fig:atoms_ab}
compares the surrogate densities for $N=2,4,8$ with the uniform-driven one. For
$\mu=2.5$ every surrogate atom produces a divergent peak, whereas the
uniform-driven density is smooth and vanishes at the edges of the support only
logarithmically. For Poissonian waiting times ($\tau=1$) the peaks are milder,
and the uniform-driven density vanishes at the edges as a power.
Figure~\ref{fig:frozen2} shows the Kolmogorov distance between the
uniform-driven density and its surrogates for $N=2$--$32$. It decreases
monotonically with $N$ in all cases. For small $N$, and $\mu=3.5$, it is
comparable with the Poissonian case ($0.087,\,0.061,\,0.041$ against
$0.092,\,0.056,\,0.035$ for $N=2,3,4$); for $\mu=2.5$ it is about twice as large
($0.155,\,0.128,\,0.093,\,0.062,\,0.045$ for $N=2,3,4,6,8$). For $N\ge8$ it
decays as $N^{-1.05}$ ($\mu=2.5$), $N^{-1.26}$ ($\mu=3.5$) and $N^{-1.66}$
(Poisson), down to $0.011$, $0.0028$ and $0.0010$ at $N=32$, with a sampling
error of about $5\times10^{-4}$. For $\mu=2.5$ the rate is close to the $N^{-1}$
of Proposition~\ref{prop:atoms}; for $\mu=3.5$ the slowly varying factor
$(\ln N)^{-(\mu-2)}$ is stronger and the apparent rate faster. In all cases the
convergence is slower than for Poissonian renewal.

\section{Discussion\label{sec:discussion}}

\begin{summary}
For heavy-tailed waiting times the stationary density is organized by single
long epochs, read through the logarithmic clock of the frozen flows. Its
singularities, edges and tails are universal functions of the single-epoch
probability, while the system enters only through positions and rates of the
frozen fixed points.
\end{summary}

All the results of this work rest on one observation: in one dimension, every
frozen flow is exactly linear in its own coordinate, so that the time spent
near a frozen fixed point, or the logarithm of a large value in the unstable
regime, measures the age of the current run of epochs. Heavy tails then
transfer the single-big-jump property of the waiting times to the state: near
the frozen fixed points, near the edges of the support and in the tails, the
stationary state is dominated by histories in which one epoch, or one run, has
lasted for a logarithmically long time. The resulting asymptotic laws are
universal, in the sense that the waiting times enter only through $P_1$ or
$\Psi$, evaluated at a logarithmic time, the jump law only through the weight
of an atom, the density at an edge or, for the tails, the weights of the
unstable values and the mean rate $\langle\lambda\rangle_\xi$, and the system
only through the position of a frozen fixed point and the rate there, or
through the growth rates of the unstable frozen flows.

For Poissonian renewal the same mechanism gives power laws, because $P_1$ is an
exponential and the logarithmic clock turns it into a power of the distance; in
the unstable regime the tails are power laws as well, with the Kesten exponent,
which is set by the whole jump law rather than by a single epoch. The exponents
then depend on all the parameters, and a divergence
at a frozen fixed point, or a finite moment of the stationary state, depends on
their values. For subexponential waiting times, instead, the qualitative
features are robust: every atom produces a divergent peak, continuous jump laws
produce logarithmically slow edges, and in the unstable regime every moment
diverges. In this sense, heavy-tailed intermittent forcing makes the
stationary statistics of the driven system much more sensitive to the atoms
and to the extreme values of the jump law, through the long epochs, than to its
typical values.

The cumulant route of Papers~I and~II and the frozen-noise route followed here
are complementary. The first gives the memory kernel and, through it, the
averages of smooth observables; for heavy tails its long-lag coefficients are
the moments of the jump law, and the long-lag kernel is an average over the
frozen flows weighted by $\xi^2p(\xi)$, an expression of the same single-epoch
dominance. The second gives the stationary density, whose fine structure, the
peaks at the fixed points of the atoms, the edges and the tails, is fixed by
global properties of the jump law and of the waiting-time tail that no finite
truncation of the kernel can capture.

\paragraph{Relation to known results.} For dichotomous Markov noise the
stationary density of one-dimensional systems, with its support and its
power-law behaviour at the frozen fixed points, is
classical~\cite{hlNoiseInducedTransitions,Bena_Ioanna_Dichotomous_2006}. For
Poissonian renewal and general jump laws the support, the power-law
singularities and the Kesten tails were obtained in Ref.~\cite{bmCSF216}; Theorem~\ref{thm:edge}(ii) recovers the exponent found
there and specifies when the singularity is a divergence. Random affine
recursions with a Cram\'er condition have power-law tails with the Kesten
exponent~\cite{Kesten1973,gAAP1,bdm2016}, whereas those with a subexponential
integrated tail of the logarithm of the multiplier have slowly varying
tails~\cite{dSPA126}; Theorem~\ref{thm:tails} uses the latter result for the
renewal instants and adds the contribution of the current epoch, with the
prefactor $1+|\lambda|/\langle\lambda\rangle_\xi$, which is the relevant one for
continuous-time observations. The single-big-jump principle of subexponential
distributions~\cite{foss2013,embrechts1997} and its physical
applications~\cite{vbbPRE100} underlie all the asymptotic statements, and the
slow onset of the single-big-jump regime for stretched
exponentials~\cite{bhARXIV2026} explains the slow convergence of the
prefactors observed for these laws. The results that are new, to our
knowledge, are the logarithmic clock and its consequences: the universal
divergence at every frozen fixed point of an atom, with the under-sampling of
the peaks at the renewal instants; the logarithmically slow edges for
continuous jump laws; the continuous-time tails in the unstable regime, with
their dependence on several unstable values; and the lower bound on the
convergence of discrete approximations of the jump law.

\section{Conclusions\label{sec:conclusions}}

For a one-dimensional system driven by intermittent forcing with
subexponential waiting times, the distance from a frozen fixed point is a
logarithmic clock that reads the age of the current run of epochs. As a
consequence the stationary density diverges at the fixed point of every atom
of the jump law, with the universal profile
$w\Psi(\lambda^{-1}\ln(1/r))/(\tau\lambda r)$ at a distance $r$; sampling at
the renewal instants underestimates these peaks, because the renewal instants
under-sample the long epochs; for continuous jump laws the density vanishes at
the edges of its support only as $P_1$ evaluated at a logarithm, i.e.\ as a
power of $1/\ln(1/r)$ for power-law waiting times; and, when some frozen flows
are unstable, the stationary law has tails that decay more slowly than any
power, without a Kesten exponent, so that no positive moment is finite. Discrete
approximations of a continuous jump law that reproduce its correlation
functions to high order converge to the true stationary law no faster than
the inverse number of atoms. These results are proved under explicit
hypotheses, for general one-dimensional systems and, for the tails, for the
LIMI/CAM model; for more general drifts the tails are derived. All of them are
confirmed numerically, with exact methods, on the LIMI/CAM model.

The same single-epoch mechanism controls other properties of the driven
system, which will be presented separately and on which the results above do
not depend: the relaxation of the driven variable and, through the same
logarithmic clock, the waiting time for strong events, i.e.\ for approaching
the edge of the support. Wide and unbounded jump
laws, for which the extreme values of the support are themselves a matter of
scale, correlated amplitudes and durations, and vector states are natural
extensions of the present framework.

\section*{CRediT authorship contribution statement}
\textbf{M.~Bianucci:} Conceptualization, Methodology, Formal analysis,
Software, Writing -- original draft. \textbf{R.~Mannella:} Validation,
Writing -- review \& editing.

\section*{Declaration of competing interest}
The authors declare that they have no known competing financial interests or
personal relationships that could have appeared to influence the work
reported in this paper.

\section*{Declaration of generative AI and AI-assisted technologies in the writing process}
During the preparation of this work the authors used Claude (Anthropic) in
order to assist with language editing and the organization of the text, and
to check derivations and numerical calculations. After using this tool, the
authors reviewed and edited the content as needed and take full
responsibility for the content of the publication.

\section*{Data availability}
The codes used for all the calculations and figures of this work are
available from the corresponding author upon reasonable request.

\section*{Acknowledgments}
This research did not receive
any specific grant from funding agencies in the public, commercial, or
not-for-profit sectors.

\appendix
\section{Proofs\label{app:proofs}}

Throughout, $C$ denotes constants that depend only on the system and on the
laws of the forcing, and may change from line to line. We use two properties
of a non-increasing function $G$ that is long-tailed, i.e.\
$G(\vartheta+s)/G(\vartheta)\to1$ for every fixed $s$: for every
$\varepsilon>0$ there are $C_\varepsilon,\vartheta_\varepsilon$ such that
$G(\vartheta-z)\le C_\varepsilon e^{\varepsilon z}G(\vartheta)$ for
$0\le z\le\vartheta-\vartheta_\varepsilon$, and $e^{\varepsilon\vartheta}G(\vartheta)\to\infty$,
i.e.\ $G$ decays more slowly than any exponential. For the first, let
$G(s)\le e^\varepsilon G(s+1)$ for $s\ge\vartheta_\varepsilon$; then
$G(\vartheta-z)\le e^{\varepsilon\lceil z\rceil}G(\vartheta-z+\lceil z\rceil)
\le e^{\varepsilon(z+1)}G(\vartheta)$, so that $C_\varepsilon=e^\varepsilon$. The
second follows from the first, with $\varepsilon/2$ and
$z=\vartheta-\vartheta_{\varepsilon/2}$.
These give the following statement, used repeatedly.

\begin{lemma}[Random shifts of a long-tailed clock]
\label{lem:shift}
Let $G$ be bounded, non-increasing and long-tailed, and let $Z$ be a random variable with
$\Pr[Z>z]\le Ce^{-\alpha z}$ for some $\alpha>0$. Then
$\mathbb E[G(\vartheta-Z)]\sim G(\vartheta)$ as $\vartheta\to\infty$.
\end{lemma}

\begin{proof}
Fix $0<\varepsilon<\alpha$. On $\{Z\le\vartheta-\vartheta_\varepsilon\}$ the ratio
$G(\vartheta-Z)/G(\vartheta)$ tends to one pointwise and is bounded by
$\max(1,C_\varepsilon e^{\varepsilon Z})$, which is integrable, since
$G(\vartheta-Z)\le G(\vartheta)$ for $Z\le0$; dominated convergence gives the
limit one. On the complement the contribution is at most
$\sup G\cdot\Pr[Z>\vartheta-\vartheta_\varepsilon]/G(\vartheta)
\le C'e^{-\alpha\vartheta}/G(\vartheta)\to0$.
\end{proof}

\subsection{Proof of Proposition~\ref{prop:palm}\label{app:palm}}

\begin{proof}
Let $\mathbb E^0$ denote the Palm expectation of the stationary renewal
process, under which a renewal occurs at $t=0$. Under $\mathbb E^0$ the state
$x(0)$ has the law $\pi_{\rm R}$, and the epoch $(\xi_0,\theta_0)$ that starts at
$0$ is independent of $x(0)$, which depends only on the previous epochs, with
$\xi_0$ and $\theta_0$ independent. For $0\le t<\theta_0$,
$x(t)=\phi^t_{\xi_0}(x(0))$. The cycle formula of stationary point
processes~\cite{bbPalm} gives, for every bounded measurable $\varphi$,
\[
\mathbb E\big[\varphi(x)\big]=\frac1\tau\,\mathbb E^0\Big[\int_0^{\theta_0}\varphi\big(\phi^t_{\xi_0}(x(0))\big)\,\mathrm dt\Big]
=\int_0^\infty\frac{\Psi(t)}{\tau}\,\mathbb E\big[\varphi\big(\phi^t_\xi(x_{\rm R})\big)\big]\,\mathrm dt ,
\]
with $\xi\sim p$ and $x_{\rm R}\sim\pi_{\rm R}$ independent, which is
Eq.~\eqref{eq:palm}.
\end{proof}

\subsection{Proofs for Section~\ref{sec:clock}\label{app:clock}}

\begin{proof}[Proof of Lemma~\ref{lem:runs}]
Mark each epoch according to whether its amplitude is $\xi_i$. Since the
epochs are independent and identically distributed, the runs of value $\xi_i$
and the runs of other values alternate, and the cycles formed by a run of
value $\xi_i$ and the following run form a renewal process. A run of value
$\xi_i$ consists of $K+1$ epochs with $\Pr[K\ge k]=w_i^k$, and has the length
$L$, of mean $\tau/(1-w_i)$; the following run has mean length $\tau/w_i$. By
the renewal--reward theorem, the stationary probability that a run of value
$\xi_i$ is in progress with an age larger than $\vartheta$ is
$\mathbb E[(L-\vartheta)^+]$ divided by the mean length of a cycle,
$\tau/[w_i(1-w_i)]$, which is Eq.~\eqref{eq:runs}. (i) For exponential waiting
times $L$ is exponential with rate $(1-w_i)/\tau$. (ii) Since
$\mathbb E[z^{K+1}]<\infty$ for some $z>1$, the tail of a random sum of
subexponential variables is $\Pr[L>\vartheta]\sim\mathbb E[K+1]\,\Psi(\vartheta)$~\cite{foss2013};
integrating, $\int_\vartheta^\infty\Pr[L>s]\,\mathrm ds\sim\tau P_1(\vartheta)/(1-w_i)$.
\end{proof}

\noindent In particular, for subexponential waiting times $G_i$ and $g_i$ are
long-tailed and decay more slowly than any exponential, since $\Psi$ and $P_1$
do.

\begin{lemma}[State at the start of a run]
\label{lem:start}
Under the hypotheses of Theorem~\ref{thm:edge}, let $x_{\rm s}$ be the state at
the start of the current run of value $\xi_i$. Then $x_{\rm s}$ is independent
of the age and of the length of the run, and it has a density that is bounded
in a neighbourhood of $x_i^*$. The same holds at a renewal instant at which
the epoch that ends has the value $\xi_i$, for the state at the start of the
run of value $\xi_i$ that contains this epoch and the time elapsed since that
start.
\end{lemma}

\begin{proof}
The run starts at the renewal that ends an epoch $(\xi',\theta')$ with
$\xi'\ne\xi_i$, so that $x_{\rm s}=\phi^{\theta'}_{\xi'}(x')$, where $x'$ is the
state at the start of that epoch. The pair $(\xi',\theta')$, the state $x'$ and
the epochs of the current run are independent, and in the renewal--reward
formula the current run is weighted only by its own length, so that $x_{\rm s}$
is independent of it. At a renewal instant, under the Palm law, the epochs
before it are independent, identically distributed and not weighted, so that
$x_{\rm s}$ is independent of the epochs of the run that ends with the last
of them. For fixed $\xi'$ and $x'$, the map
$\theta'\mapsto\phi^{\theta'}_{\xi'}(x')$ is strictly monotone with derivative
$f_{\xi'}$, so that the density of $x_{\rm s}$ at $y$ is at most
$\|\psi\|_\infty/|f_{\xi'}(y)|$. Since $f_{\xi'}(y)=f_{\xi_i}(y)+\epsilon(\xi'-\xi_i)I(y)$,
$f_{\xi_i}(x_i^*)=0$, $I(x_i^*)\ne0$ and $|\xi'-\xi_i|\ge\delta_0>0$ on the
support, $|f_{\xi'}(y)|\ge\epsilon\delta_0|I(x_i^*)|/2$ for $|y-x_i^*|<r_0$, with
$r_0>0$ small enough and independent of $\xi'$. Averaging over $\xi'$ and $x'$
gives the bound.
\end{proof}

\begin{proof}[Proof of Theorem~\ref{thm:edge}]
Within a run all the epochs have the value $\xi_i$, so the system follows the
same frozen flow through the renewals of the run. In the coordinate
$h:=h_{\xi_i}$, at the age $A$ of the current run,
$h(x)=h(x_{\rm s})\,e^{-\lambda_iA}$. Since $h$ is continuously differentiable,
increasing, with $h(x_i^*)=0$ and $h'(x_i^*)=1$, the event $|x-x_i^*|<r$ is the
event $|h(x)|<\rho_\pm(r)$, on the side $\pm$ of $x_{\rm s}$, with
$\rho_\pm(r)=r[1+o(1)]$. Let $Z:=\lambda_i^{-1}\ln\big(1/|h(x_{\rm s})|\big)$,
which is bounded from below because the visited region is bounded. By
Lemma~\ref{lem:start}, $Z$ is independent of $A$, and
$\Pr[Z>z]=\Pr\big[|h(x_{\rm s})|<e^{-\lambda_iz}\big]\le Ce^{-\lambda_iz}$. Hence
\[
F_i(r)=\mathbb E\big[G_i(\vartheta_{\rho}-Z)\big],\qquad
\vartheta_\rho:=\lambda_i^{-1}\ln(1/\rho),
\]
up to the replacement of $\rho$ by $\rho_\pm$ on the two sides, which changes
$\vartheta_\rho$ by $o(1)$.

(i) By Lemma~\ref{lem:runs}, $G_i$ is long-tailed and decays more slowly than
any exponential, so that Lemma~\ref{lem:shift} gives
$F_i(r)\sim G_i(\vartheta_r)\sim w_iP_1(\vartheta_r)$. For the density, split the
stationary law near $x_i^*$ according to the current amplitude. If it differs
from $\xi_i$, then, by Proposition~\ref{prop:palm}, $x=\phi^a_\xi(x_{\rm R})$, with
$a$ of density $f_e\le1/\tau$, and the argument of Lemma~\ref{lem:start} shows
that this part has a density bounded near $x_i^*$. If it is $\xi_i$, the density
of $|h(x)|$ at $\rho$ is
$\mathbb E[g_i(\vartheta_\rho-Z)]/(\lambda_i\rho)$, the differentiation under
the expectation being justified by the boundedness of $g_i$, and
Lemma~\ref{lem:shift} applied to $g_i$ gives $g_i(\vartheta_\rho)/(\lambda_i\rho)[1+o(1)]$.
Summing the two sides, with $h'(x_i^*\pm r)=1+o(1)$, and using
Eq.~\eqref{eq:runs_sub}, the density is
$w_i\Psi(\vartheta_r)/(\tau\lambda_ir)\,[1+o(1)]+O(1)$, and the bounded term is
negligible because $\Psi(\vartheta_r)/r=\Psi(\vartheta_r)e^{\lambda_i\vartheta_r}\to\infty$.

(ii) For Poissonian renewal $G_i(\vartheta)=w_i\min\{1,e^{-\lambda_i\eta_i\vartheta}\}$,
so that
\[
F_i(r)=w_i\,\mathbb E\Big[\min\Big\{1,\Big(\frac{\rho}{|h(x_{\rm s})|}\Big)^{\eta_i}\Big\}\Big]
=w_i\rho^{\eta_i}\,\mathbb E\big[|h(x_{\rm s})|^{-\eta_i};|h(x_{\rm s})|>\rho\big]
+w_i\Pr\big[|h(x_{\rm s})|\le\rho\big].
\]
Hence $\rho^{-\eta_i}F_i(r)=w_i\,\mathbb E\big[\min\{\rho^{-\eta_i},
|h(x_{\rm s})|^{-\eta_i}\}\big]$, which tends to $C_i$, finite or infinite, by
monotone convergence; since $\rho=r[1+o(1)]$, $F_i(r)\sim C_ir^{\eta_i}$ if
$C_i<\infty$. Since $|h(x_{\rm s})|$ has a bounded density near zero and is
bounded, the last term of the decomposition is $O(\rho)$, and
$\mathbb E[|h(x_{\rm s})|^{-\eta_i};|h(x_{\rm s})|>\rho]$ is bounded if
$\eta_i<1$, so that $C_i<\infty$, $O(\ln(1/\rho))$ if $\eta_i=1$ and
$O(\rho^{1-\eta_i})$ if $\eta_i>1$, which gives the remaining bounds.
\end{proof}

\begin{proof}[Proof of Corollary~\ref{cor:renewal}]
At a renewal instant, under the Palm law, the epoch that ends there has the
value $\xi_i$ with probability $w_i$. Given this, the number of epochs of value
$\xi_i$ that precede it without interruption is independent of the durations,
with $\Pr[K\ge k]=w_i^k$, so that the time elapsed since the start of the run of
value $\xi_i$ that contains it has the law of the length $L$ of
Lemma~\ref{lem:runs}, and it is independent of the state $x_{\rm s}$ at that
start (Lemma~\ref{lem:start}). As in the proof of
Theorem~\ref{thm:edge}, $F_i^{\rm R}(r)=w_i\,\mathbb E\big[\Pr[L>\vartheta_\rho-Z]\big]$,
and Lemma~\ref{lem:shift}, applied to the long-tailed function
$\Pr[L>\cdot]\sim\Psi/(1-w_i)$, gives the first relation. The ratio tends to zero
because, for a long-tailed $\Psi$, $\tau P_1(\vartheta)\ge\int_\vartheta^{\vartheta+s}\Psi
\ge s\,\Psi(\vartheta+s)$ for every $s$, so that $\Psi(\vartheta)/P_1(\vartheta)\to0$.
\end{proof}

\begin{proof}[Proof of Theorem~\ref{thm:edge2}]
We write the proof for frozen flows that are linear near $(x_e,\xi_e)$,
$h_\xi(x)=x-x^*(\xi)$, as in the LIMI/CAM model; in general the same steps hold
in the coordinates $h_\xi$, whose derivatives are uniformly close to one near
$(x_e,\xi_e)$ by the regularity of $f_\xi(x)$ in $(x,\xi)$, at the cost of
factors $1+o(1)$. Let $\Delta(\xi):=x_e-x^*(\xi)\ge0$; near $\xi_e$, the law of
$\Delta$ has the density $p(\xi)/x^{*\prime}(\xi)\to p(\xi_e)/x^{*\prime}(\xi_e)$.
Every state lies in $S$, i.e.\ below $x_e$.

\emph{Step 1: renewal sampling.} Let $q(\delta):=\Pr[x_e-x_{\rm R}<\delta]$,
with $x_{\rm R}=\phi^\theta_\xi(x')$, where $x'\sim\pi_{\rm R}$ is the state at the
previous renewal, independent of $(\xi,\theta)$. Since
$x_{\rm R}-x^*(\xi)=(x'-x^*(\xi))e^{-\lambda(\xi)\theta}$ and $x'\le x_e$,
$x_e-x_{\rm R}\ge\Delta(\xi)(1-e^{-\lambda(\xi)\theta})$. Hence
$q(\delta)\le\Pr[\Delta<\sqrt\delta]+\Pr[1-e^{-\lambda\theta}<\sqrt\delta]\le C\sqrt\delta$,
because $p$ is bounded near $\xi_e$ and $\psi$ is bounded. Refining: if
$x'\le x^*(\xi)$, then $x_e-x_{\rm R}=\Delta+(x^*(\xi)-x')e^{-\lambda\theta}$, which
is smaller than $\delta$ only if $\Delta<\delta$ and
$\theta>\lambda^{-1}\ln[(x^*(\xi)-x')/(\delta-\Delta)]$; if $x'>x^*(\xi)$, then
$x_e-x_{\rm R}\ge\max\{x_e-x',\,\Delta(1-e^{-\lambda\theta})\}$. The second case
has probability at most
$q(\delta)\,\Pr[\Delta(1-e^{-\lambda\theta})<\delta]\le q(\delta)\,C\delta\ln(1/\delta)$,
by the independence of $x'$ and $(\xi,\theta)$; the last bound follows by
integrating $\Pr[\theta<C\delta/\Delta]\le C'\delta/\Delta$ over $\Delta>\delta$,
$\Delta$ having a bounded density near zero. In the first case, with
$\Delta=\delta(1-v)$ and $c:=x^*(\xi)-x'$, the probability is
\[
\delta\int_0^1\mathrm dv\,\frac{p(\xi)}{x^{*\prime}(\xi)}\,
\mathbb E\Big[\Psi\Big(\frac{\ln(1/\delta)+\ln(c/v)}{\lambda(\xi)}\Big);c\ge0\Big]
=O\big(\delta\,\Psi(\lambda_e^{-1}\ln(1/\delta))\big),
\]
by Lemma~\ref{lem:shift}, whose proof only uses a bound on the tail of the
shift, here uniform in $\delta$. Indeed, the shift $\ln(1/v)\ge0$ only
decreases $\Psi$; $\Pr[c<s]\le q(s+\delta)\le C\sqrt{s+\delta}$, so that the
event $c<\delta$ has probability $O(\sqrt\delta)$, which is
$o\big(\Psi(\lambda_e^{-1}\ln(1/\delta))\big)$ because $\Psi$ decays more slowly
than any exponential, and on its complement
$\Pr[\ln(1/c)>z]\le2Ce^{-z/2}$ for every $z$; finally, the dependence of
$\lambda$ on $\xi$ changes the argument by $O(\delta\ln(1/\delta))$. Therefore
$q(\delta)[1-C\delta\ln(1/\delta)]=O\big(\delta\Psi(\lambda_e^{-1}\ln(1/\delta))\big)$,
and $q(\delta)=O\big(\delta\Psi(\lambda_e^{-1}\ln(1/\delta))\big)$.

\emph{Step 2: continuous time.} By Proposition~\ref{prop:palm},
$x=\phi^a_\xi(x_{\rm R})$, with $a\sim f_e$ independent of $(\xi,x_{\rm R})$. If
$x_{\rm R}>x^*(\xi)$, then $x_e-x\ge x_e-x_{\rm R}$, and this case contributes at
most $q(r)=O(r\Psi(\vartheta_e))=o(rP_1(\vartheta_e))$, with
$\vartheta_e:=\lambda_e^{-1}\ln(1/r)$, since $\Psi/P_1\to0$. If
$x_{\rm R}\le x^*(\xi)$, then $x_e-x=\Delta+(x^*(\xi)-x_{\rm R})e^{-\lambda a}$, and,
with $\Delta=r(1-v)$ and $c:=x^*(\xi)-x_{\rm R}$, this case contributes
\[
r\int_0^1\mathrm dv\,\frac{p(\xi)}{x^{*\prime}(\xi)}\,
\mathbb E\Big[P_1\Big(\frac{\ln(1/r)+\ln(c/v)}{\lambda(\xi)}\Big);c\ge0\Big]
\sim\frac{p(\xi_e)}{x^{*\prime}(\xi_e)}\,r\,P_1(\vartheta_e),
\]
by Lemma~\ref{lem:shift} applied to $P_1$ and dominated convergence in $v$.
Here, given $\Delta<r$, $\Pr[c<0]\le q(r)\to0$; $\Pr[0\le c<s]\le q(s+r)=O(s+r)$
by Step 1, so that the event $c<r$ contributes $O(r\,q(2r))=o(rP_1(\vartheta_e))$,
and on its complement $\Pr[\ln(1/c)>z]\le Ce^{-z}$; and the dependence of
$\lambda$ on $\xi$ changes the argument by $O(r\ln(1/r))$.
\end{proof}

\subsection{Proof of Theorem~\ref{thm:tails}\label{app:tails}}

Let $\lambda^-(\xi):=\max\{-\lambda(\xi),0\}$, so that $\lambda^-=|\lambda|$ for
the unstable amplitudes and $\lambda^-=0$ otherwise, and let
$\Lambda:=\operatorname{ess\,sup}\lambda^-$. For a nonincreasing function $H$
let $G_H(s):=\int_{\lambda<0}p(\xi)\,H\big(s/|\lambda(\xi)|\big)\,\mathrm d\xi$.
The following lemma controls the amplitudes with small $|\lambda|$, which
include the marginal value $\lambda=0$.

\begin{lemma}[Marginal amplitudes]
\label{lem:marginal}
Let $\xi\sim p$ have compact support, with $\Pr[\lambda^-(\xi)>0]>0$, and let
$Z\ge0$ be independent of $\xi$, with a tail $H(t):=\Pr[Z>t]$ that satisfies
(H1) and (H2) of Eq.~\eqref{eq:H12}. Then, for every $\gamma>0$, as
$s\to\infty$,
\[
\Pr\big[\lambda^-(\xi)Z+\ln(1+\gamma Z)>s\big]\sim\Pr\big[\lambda^-(\xi)Z>s\big]=G_H(s).
\]
\end{lemma}

\begin{proof}
The lower bound is immediate, since $\ln(1+\gamma Z)\ge0$. For the upper
bound, fix $\Lambda'\in(0,\Lambda)$, so that $q':=\Pr[\lambda^-\ge\Lambda']>0$,
and $\underline{\lambda}\in(0,\Lambda'/2)$, and let $\ell(s):=\ln(1+\gamma s^2)$. On
$\{Z\le s^2\}$, $\ln(1+\gamma Z)\le\ell(s)$; hence
\[
\Pr\big[\lambda^-Z+\ln(1+\gamma Z)>s\big]\le H(s^2)
+\Pr\big[\lambda^-Z>s-\ell(s),\ \lambda^-\ge\underline{\lambda}\big]
+\Pr\big[\underline{\lambda}Z>s-\ell(s)\big].
\]
In the second term $Z>t-\ell(s)/\underline{\lambda}$, with $t:=s/\lambda^-\ge s/\Lambda$.
For large $s$, $\ell(s)\le3\ln s\le6\ln t$, so that the second term is at most
$\mathbb E\big[H(t-c\ln t);\lambda^-\ge\underline{\lambda}\big]$ with $c=6/\underline{\lambda}$, i.e.,
by (H1), uniformly in $t\ge s/\Lambda$, at most $[1+o(1)]\,G_H(s)$. For the
other two terms, $G_H(s)\ge q'H(s/\Lambda')$; for large $s$,
$s^2\ge s/(2\underline{\lambda})$ and $s-\ell(s)\ge s/2$, so that, with $t':=s/\Lambda'$
and $K:=\Lambda'/(2\underline{\lambda})$,
\[
\frac{H(s^2)+H\big((s-\ell(s))/\underline{\lambda}\big)}{G_H(s)}\le
\frac{2H(Kt')}{q'H(t')} .
\]
Therefore $\limsup_{s\to\infty}\Pr[\lambda^-Z+\ln(1+\gamma Z)>s]/G_H(s)\le
1+(2/q')\limsup_{t'\to\infty}H(Kt')/H(t')$, and the last term vanishes as
$\underline{\lambda}\to0$, i.e.\ $K\to\infty$, by (H2).
\end{proof}

\begin{proof}[Proof of Theorem~\ref{thm:tails}]
\emph{Step 1: recursion.} The variable $u=1+\beta x$ obeys
$\dot u=-\lambda(\xi)u+\gamma$, so that over an epoch $u\mapsto Au+B$, with
\[
A=e^{-\lambda(\xi)\theta}>0,\qquad
B=\gamma\int_0^\theta e^{-\lambda(\xi)s}\,\mathrm ds>0,
\]
i.e.\ $B=\gamma(1-A)/\lambda(\xi)$ for $\lambda\ne0$ and $B=\gamma\theta$ for
$\lambda=0$. The half-line $u>0$ is invariant.
Since $\mathbb E\ln A=-\tau\langle\lambda\rangle_\xi<0$ and
$\mathbb E\ln^+B<\infty$, the recursion has a unique stationary law, that of
$u_{\rm R}$~\cite{bdm2016}.

\emph{Step 2: renewal sampling.} Since $e^{-\lambda s}\le e^{\lambda^-\theta}$
for $0\le s\le\theta$, $A\le e^{\lambda^-\theta}$ and
$B\le\gamma\theta\,e^{\lambda^-\theta}$, so that
\[
\ln A\le\ln(A\vee B)\le\lambda^-(\xi)\,\theta+\ln(1+\gamma\theta).
\]
For $s>0$, $\Pr[\ln A>s]=\Pr[\lambda^-\theta>s]=G_\Psi(s)$, and, by
Lemma~\ref{lem:marginal} with $Z=\theta$ and $H=\Psi$, the upper bound has the
same asymptotic tail. Hence
\[
\Pr[\ln(A\vee B)>s]\sim G_\Psi(s)=\int_{\lambda<0}p(\xi)\,\Psi\big(s/|\lambda(\xi)|\big)\,\mathrm d\xi ,
\qquad
\int_y^\infty G_\Psi(s)\,\mathrm ds=\tau\langle\lambda\rangle_\xi\,\bar F_{\rm R}(y).
\]
The integrated tail of $\ln(A\vee B)$ is therefore tail-equivalent to a
subexponential distribution, hence subexponential. Moreover
$\ln^+(A\vee B)\le\Lambda\theta+\ln(1+\gamma\theta)\le C(1+\theta)$, so that
$\mathbb E\big[(\ln^+(A\vee B))^{1+\delta}\big]<\infty$ and
$\mathbb E\ln^+B<\infty$, and $\mathbb E\ln A=-\tau\langle\lambda\rangle_\xi$ is
finite and negative. Under these hypotheses, with $B>0$, the tail of the
stationary law of a random affine recursion is~\cite[Theorem~3.1]{dSPA126}
\[
\Pr[u_{\rm R}>y]\sim\frac{1}{-\mathbb E\ln A}\int_{\ln y}^\infty\Pr[\ln(A\vee B)>s]\,\mathrm ds
\sim\bar F_{\rm R}(\ln y),
\]
which, with $u=1+\beta x$ and the long-tailed property, gives the first relation
in Eq.~\eqref{eq:tails}.

\emph{Step 3: continuous time.} By Proposition~\ref{prop:palm},
$u_{\rm st}$ is the image of $u_{\rm R}$ through the current epoch, of amplitude
$\xi\sim p$ and age $a\sim f_e$, independent of $u_{\rm R}$:
\[
u_{\rm st}=u_{\rm R}\,e^{-\lambda(\xi)a}+\gamma\int_0^ae^{-\lambda(\xi)s}\,\mathrm ds .
\]
Hence $u_{\rm R}e^{-\lambda a}\le u_{\rm st}\le(u_{\rm R}+\gamma a)e^{\lambda^-a}
\le(1+u_{\rm R})(1+\gamma a)e^{\lambda^-a}$. Let $V:=\ln u_{\rm R}$,
$Y:=-\lambda(\xi)a$, $V':=\ln(1+u_{\rm R})$ and
$Y':=\lambda^-(\xi)a+\ln(1+\gamma a)$. Then $V+Y\le\ln u_{\rm st}\le V'+Y'$, with
$V$ independent of $Y$ and $V'$ independent of $Y'$. By Step 2 the laws of $V$
and $V'$ have tails asymptotic to $\bar F_{\rm R}$, which is subexponential
(for $V'$ by the long-tailed property). Since $\Pr[a>t]=P_1(t)$,
$\Pr[Y>y]=G_{P_1}(y)$ for $y>0$, and, by Lemma~\ref{lem:marginal} with $Z=a$
and $H=P_1$, $\Pr[Y'>y]\sim G_{P_1}(y)$. By hypothesis
$G_{P_1}(y)\sim c\,\bar F_{\rm R}(y)$, and the tail of the sum of two
independent variables, one subexponential and the other with a tail
asymptotic to a constant times it, is the sum of the tails~\cite{foss2013}: both $\Pr[V+Y>y]$ and
$\Pr[V'+Y'>y]$ are asymptotic to $\bar F_{\rm R}(y)+G_{P_1}(y)$. This is the
second relation in Eq.~\eqref{eq:tails}, again with $u=1+\beta x$. Finally, a
subexponential tail decays more slowly than any exponential of $\ln X$, i.e.\
than any power of $X$, so that all the moments diverge.
\end{proof}

\subsection{Proof of Proposition~\ref{prop:atoms}\label{app:atoms}}

\begin{lemma}[Bounded density in the interior]
\label{lem:bounded}
Under the hypotheses of Proposition~\ref{prop:atoms}, the stationary density
driven by $p$ is bounded on every compact subset of the interior of the
support.
\end{lemma}

\begin{proof}
Let $K$ be a compact subset of the interior of the support, and let $\delta>0$
be such that the closed $\delta$-neighbourhood $K'$ of $K$ is also in the
interior. For a state $x'$ of the visited region and a bounded, non-increasing
and integrable function $g\ge0$ on $[0,\infty)$, let
\[
k_g(y;x'):=\int p(\xi)\,\frac{g\big(t_\xi(y;x')\big)}{|f_\xi(y)|}\,
\mathbb 1\{y\text{ lies between }x'\text{ and }x^*(\xi)\}\,\mathrm d\xi ,
\]
where $t_\xi(y;x')$ is the time that the frozen flow of $\xi$ takes from $x'$
to $y$. Since $t\mapsto\phi^t_\xi(x')$ is strictly monotone with derivative
$f_\xi(\phi^t_\xi(x'))$, $k_\psi(\cdot\,;x')$ is the density of
$\phi^\theta_\xi(x')$, with $\xi\sim p$ and $\theta\sim\psi$, and
$k_{f_e}(\cdot\,;x')$ that of $\phi^a_\xi(x')$, with $a\sim f_e$.

We first show that $k_g(y;x')\le C\,[1+\ln^+(1/|x'-y|)]$ for $y\in K'$,
uniformly in $x'$. Let $z:=y-x^*(\xi)$ and $D:=|x'-y|$. Since $|x^{*\prime}|\ge
c_1>0$, $\mathrm d\xi\le\mathrm dz/c_1$; since each frozen flow has a single
hyperbolic fixed point, $|f_\xi(y)|\ge c_2|z|$ on the visited region. Where
$|z|\ge c_3D$, with $c_3\in(0,1/2)$ fixed below, we bound $g\le g(0)$, and the
contribution is at most
$\|p\|_\infty g(0)(c_1c_2)^{-1}\int_{c_3D\le|z|\le Z}\mathrm dz/|z|\le
C[1+\ln^+(1/D)]$, with $Z$ the diameter of the visited region. Where
$|z|<c_3D$, $|x'-x^*(\xi)|\ge D/2$; since $h_\xi$ is bi-Lipschitz, uniformly in
$\xi$, $|h_\xi(y)|\le C_4|z|$ and $|h_\xi(x')|\ge c_4D$, so that
$t_\xi=\lambda(\xi)^{-1}\ln\big(|h_\xi(x')|/|h_\xi(y)|\big)\ge\lambda_{\max}^{-1}
\ln\big(c_4D/(C_4|z|)\big)$, which is positive for $c_3<c_4/C_4$. Since $g$ is
non-increasing, this contribution is at most
\[
\frac{\|p\|_\infty}{c_1c_2}\int_{|z|<c_3D}
g\Big(\lambda_{\max}^{-1}\ln\frac{c_4D}{C_4|z|}\Big)\frac{\mathrm dz}{|z|}
\le\frac{2\lambda_{\max}\|p\|_\infty}{c_1c_2}\int_0^\infty g(u)\,\mathrm du ,
\]
independently of $D$.

Now $\pi_{\rm R}$ has the density $q_{\rm R}(y)=\mathbb E[k_\psi(y;x')]$, with
$x'\sim\pi_{\rm R}$, since the state at a renewal is the image of the state at
the previous one through an independent epoch; and, by
Proposition~\ref{prop:palm}, $P_{\rm st}(y)=\mathbb E[k_{f_e}(y;x_{\rm R})]$,
with $x_{\rm R}\sim\pi_{\rm R}$. Here $\psi$ is non-increasing by hypothesis,
and $f_e=\Psi/\tau$ always is. By the bound above and Minkowski's inequality,
$\|q_{\rm R}\|_{L^2(K')}\le C\sup_{x'}\big\|1+\ln^+(1/|x'-\cdot|)\big\|_{L^2(K')}<\infty$.
Hence, for $y\in K$, by the Cauchy--Schwarz inequality,
\[
\mathbb E\big[\ln^+(1/|x_{\rm R}-y|)\big]\le\ln^+(1/\delta)
+\|q_{\rm R}\|_{L^2(K')}\Big(\int_{-\delta}^{\delta}\ln^2|u|\,\mathrm du\Big)^{1/2}<\infty ,
\]
and $P_{\rm st}(y)\le C\big\{1+\mathbb E[\ln^+(1/|x_{\rm R}-y|)]\big\}$ is bounded on $K$.
\end{proof}

\begin{proof}[Proof of Proposition~\ref{prop:atoms}]
Let $K$ be the compact set of the statement, and $K'$ the closed
neighbourhood of $K$ of radius $\delta$, with $\delta>0$ such that $K'$ is
contained in the interior of the support. For the
surrogate, by Proposition~\ref{prop:palm}, if the current epoch has the
amplitude $\xi_k$ and an age $a$, then
$|h_{\xi_k}(x)|\le h_{\max}e^{-\lambda(\xi_k)a}$, with $h_{\max}$ a bound on $|h_\xi|$ over the
visited region; for $a\ge\lambda(\xi_k)^{-1}\ln(h_{\max}/r)$ and
$r\le r_0$, $|x-x^*(\xi_k)|\le Cr$, with $r_0\le h_{\max}$ such that
$Cr_0\le\delta$. Hence, for $r\le r_0$, the surrogate law gives the interval
$J=(x^*(\xi_k)-Cr,x^*(\xi_k)+Cr)\subset K'$ a probability at least
$w_kP_1(\lambda(\xi_k)^{-1}\ln(h_{\max}/r))$, from the current epoch alone, whereas the
continuous law gives it a probability at most $2Cr\sup_{K'}P_{\rm st}$, by
Lemma~\ref{lem:bounded}. Since the difference of the probabilities of an
interval is at most twice the Kolmogorov distance, Eq.~\eqref{eq:atoms_bound}
follows for $r\le r_0$, with $c=\max\{2C\sup_{K'}P_{\rm st},1/r_0\}$; for
$r>r_0$ the bracket is negative, since $P_1\le1$ (with $P_1=1$ at negative
arguments) and $cr>1$. For Gauss quadratures, take the atom
$\xi_k$ nearest to $\bar\xi$, whose weight is $w_k\ge c''/N$ and whose rate
differs from $\lambda=\lambda(\bar\xi)$ by $O(1/N)$, which changes the argument of
$P_1$ below by $O(\ln N/N)$. Choose $r=r_N:=\varepsilon\,w_kP_1(\lambda^{-1}\ln N)/c$,
with $0<\varepsilon<1$; then $\ln(h_{\max}/r_N)=\ln N+\ln[1/P_1(\lambda^{-1}\ln N)]+O(1)$, where
the $O(1)$ term includes $\ln(1/\varepsilon)$. For power laws the second term is
$O(\ln\ln N)$, and $P_1(\lambda^{-1}\ln(h_{\max}/r_N))=P_1(\lambda^{-1}\ln N)[1+o(1)]$;
for stretched exponentials it is $O((\ln N)^\nu)$, and, since the logarithmic
derivative of $P_1$ at $\vartheta$ is $O(\vartheta^{\nu-1})$,
$P_1(\lambda^{-1}\ln(h_{\max}/r_N))\ge b\,P_1(\lambda^{-1}\ln N)$ for large $N$, with
$b>0$ independent of $\varepsilon$, if $\nu\le1/2$. With $\varepsilon=b/2$ the bracket in
Eq.~\eqref{eq:atoms_bound} is at least $(b/2)\,w_kP_1(\lambda^{-1}\ln N)\ge
c'N^{-1}P_1(\lambda^{-1}\ln N)$. For any subexponential law choose instead
$r=r'_N:=w_kP_1(2\lambda^{-1}\ln N)/(2c)$. Since $P_1$ decays more slowly than
any exponential, $\ln[1/P_1(2\lambda^{-1}\ln N)]=o(\ln N)$, so that
$\lambda(\xi_k)^{-1}\ln(h_{\max}/r'_N)=\lambda^{-1}\ln N\,[1+o(1)]<2\lambda^{-1}\ln N$
for large $N$, and, $P_1$ being non-increasing, the bracket is at least
$w_kP_1(2\lambda^{-1}\ln N)/2\ge c'N^{-1}P_1(2\lambda^{-1}\ln N)$. Since $P_1$ is
long-tailed, $P_1(2\lambda^{-1}\ln N)$ is a slowly varying function of $N$.
\end{proof}

\section{Numerical methods\label{app:numerics}}

All the calculations use statistically independent jump amplitudes and waiting
times. With $U$ uniform on $(0,1)$, Pareto/Manneville waiting times are drawn
as $\theta=T(U^{-1/(\mu-1)}-1)$ and stretched-exponential ones as
$\theta=T[(1-\ln U)^{1/\nu}-1]$.

\paragraph{Run ages.} The ratios $G_i/(w_iP_1)$ quoted in
Section~\ref{sec:clock} follow from Eq.~\eqref{eq:runs}, with $\Pr[L>s]$
obtained from the renewal equation
$\Pr[L>s]=\Psi(s)+w_i\int_0^s\psi(v)\Pr[L>s-v]\,\mathrm dv$, solved with the
trapezoidal rule with step $0.05\,T$ up to $s=3000\,T$; halving the step and
extending the range to $4000\,T$ changes them by less than $10^{-3}$.

\paragraph{Logarithmic representation.} The singularities of
Theorem~\ref{thm:edge} live at distances $r\sim e^{-\lambda_i\vartheta}$ from the
fixed points, which underflow in double precision for
$\lambda_i\vartheta\gtrsim700$. In all frozen-noise calculations the state is
therefore stored as the index $k$ of the current atom, the sign $s$ and the
logarithm $\ell$ of the distance from the current fixed point,
$x=x_k^*+s\,e^{\ell}$. Inside an epoch $\ell\to\ell-\lambda_k\theta$ exactly;
consecutive epochs with the same value are merged. When the value changes to
$\xi_{k'}$, the new distance $|x_k^*-x_{k'}^*+s\,e^{\ell}|$ is computed
explicitly: when $e^\ell$ is below double precision, the state is at a
distance of order one from $x_{k'}^*$, and nothing is lost (the equivalent form
$\ell\to\ell+\ln\big|1+(x_k^*-x_{k'}^*)\,s\,e^{-\ell}\big|$ is used for
$\ell>30$, which does not occur in the stable regime). In this way
$\ln|x-x^*|$ is followed exactly far beyond the range of double precision.

\paragraph{Direct simulations in continuous time.} The forcing is stationary
from the start: the first renewal is drawn from the forward-recurrence density
$f_e=\Psi/\tau$, i.e.\ as $T(U^{-1/(\mu-2)}-1)$ for Pareto/Manneville waiting
times, and by inverting $P_1$ with the inverse incomplete gamma function for
stretched-exponential ones. The initial condition is generic
($x(t_0)=0.1234$, not a frozen fixed point), and stationarity was checked by
sampling at two times: $t-t_0=400$ and $800$, with $7\times10^5$ trajectories,
for Fig.~\ref{fig:frozen_a}; for the stretched-exponential density,
$7\times10^5$ trajectories sampled at $t-t_0=300$ and $600$.

\paragraph{Exact representation~\eqref{eq:palm}.} The renewal-sampled
statistics of Fig.~\ref{fig:frozen_a}, the Kolmogorov distances of
Fig.~\ref{fig:frozen2} and the results of Figs.~\ref{fig:atoms_ab}
and~\ref{fig:atoms_c} were computed by iterating the random map, with the same
logarithmic storage. $10^6$ independent copies were iterated for $400$ epochs,
after which every second epoch was sampled ($2\times10^7$ samples for the
three-state law, $10^7$ for the uniform law and its surrogates).
Continuous-time samples were obtained by applying the same update to each
renewal-sampled state, with a fresh value of $\xi$ and an age drawn
independently from $f_e$, as permitted by Proposition~\ref{prop:palm}. With
this method the uniform-driven reference density requires no discretization of
the jump law: $\xi$ is drawn directly from the uniform law. For $N=2$--$4$ the
Kolmogorov distances agree, within the statistical error of about $10^{-3}$,
with those obtained from direct simulations in continuous time. Near the edges of the support
(Fig.~\ref{fig:atoms_c}), Eq.~\eqref{eq:palm} was also integrated over $\xi$
with a $40$-point Gauss--Legendre rule, averaging over $2\times10^6$ samples of
$(x_{\rm R},a)$.

\paragraph{Tails in the unstable regime.} The tails of
Figs.~\ref{fig:tails3} and~\ref{fig:tails2} are time averages along single
long trajectories. We integrate the variable $u=1+\beta x$, which obeys
$\dot u=-\lambda(\xi)u+\gamma$, exactly over each epoch, storing $\ln u$ so as
to follow excursions to astronomically large values. Since $u$ is monotone
within an epoch, the time spent above each level $1+\beta X$ is computed in
closed form, for $200$ levels with $\ln X=2,4,\dots,400$. The tail is the total
time spent above a level divided by the total time. Each estimate combines
independent trajectories, whose dispersion gives the statistical error:
$8\times5\times10^8$ epochs for $\mu=2.5$, $32\times2.5\times10^8$ for
$\mu=3.5$, $8\times2.5\times10^8$ for stretched-exponential waiting times, and
$8\times10^8$ for Poissonian renewal. The initial transient is short compared
with the length of each trajectory, so that its effect is negligible, in
contrast with ensembles of trajectories started from a given state and
observed at a finite time, whose approach to the stationary tail at large
$\ln X$ is very slow.

\paragraph{Fits.} The exponents of $F^{\rm R}$ and $F$ quoted in
Section~\ref{sec:limi} are weighted least-squares slopes of $\ln F$ against
$\ln\ln(1/r)$, with the binomial weights $nF$, $n$ being the number of samples.
The exponents of the Poissonian tails are least-squares slopes of
$\ln\Pr[x>X]$ against $\ln X$, fitted to each trajectory; the values quoted
are their mean and its standard error. The coefficients of $(\ln X)^{-1/2}$ are
weighted least-squares fits of the logarithm of the ratio, through the origin,
for $128\le\ln X\le300$, using the levels with relative errors below $12\%$.

 \newcommand{\noop}[1]{}

\end{document}